\documentclass[11pt,reqno]{amsart}
\usepackage[letterpaper,margin=1in]{geometry}               
\usepackage{amssymb,amsmath,amsfonts,stmaryrd}
\usepackage{xcolor}
\usepackage[utf8]{inputenc}
\usepackage{comment}
\usepackage{graphicx}
\usepackage{multicol}
\usepackage{tikz-cd}
\usepackage{lipsum}
\usepackage{url}
\usepackage{adjustbox}
\usepackage{tikz}
\usepackage{bbold}
\usepackage{placeins}
\usepackage{float}
\usepackage{tikz-cd}
\usetikzlibrary{shapes.geometric,decorations.markings,arrows,decorations.pathreplacing,calc,3d}
\usepackage{arydshln}
\newcommand{\boundellipse}[3]
{(#1) ellipse (#2 and #3)
}

\usepackage{tikz}
\usetikzlibrary{cd}
\usetikzlibrary{calc}
\usetikzlibrary{decorations,decorations.pathreplacing,decorations.markings,decorations.pathmorphing}
\tikzset{squiggly/.style={decorate, decoration=snake}}

\tikzset{super thick/.style={line width=3pt}}
\tikzstyle{far>}=[decoration={markings, mark=at position 0.75 with {\arrow{>}}}, postaction={decorate}]
\tikzstyle{mid>}=[decoration={markings, mark=at position 0.55 with {\arrow{>}}}, postaction={decorate}]
\tikzstyle{mid<}=[decoration={markings, mark=at position 0.55 with {\arrow{<}}}, postaction={decorate}]
\tikzset{super thick/.style={line width=3pt}}
\tikzstyle{far>}=[decoration={markings, mark=at position 0.75 with {\arrow{>}}}, postaction={decorate}]
\tikzstyle{mid>}=[decoration={markings, mark=at position 0.55 with {\arrow{>}}}, postaction={decorate}]
\tikzstyle{mid<}=[decoration={markings, mark=at position 0.55 with {\arrow{<}}}, postaction={decorate}]
\tikzstyle{knot}=[preaction={super thick, white, draw}]
\tikzstyle{coupon}=[draw, very thick, rectangle, rounded corners=5pt]
\tikzset{Rightarrow/.style={double equal sign distance,>={Implies},->},
triplecd/.style={-,preaction={draw,Rightarrow}},
quadruplecd/.style={preaction={draw,Rightarrow,
shorten >=0pt
},
shorten >=1pt,
-,double,double
distance=0.2pt}}
\tikzset{
    tripleline/.style args={[#1] in [#2] in [#3]}{
        #1,preaction={preaction={draw,#3},draw,#2}
    }
}
\tikzstyle{triple}=[tripleline={[line width=.15mm,black] in
      [line width=.7mm,white] in
      [line width=1mm,black]}] 
\tikzset{
    quadrupleline/.style args={[#1] in [#2] in [#3] in [#4]}{
        #1,preaction={preaction={preaction={draw,#4},draw,#3}, draw,#2}
    }
}
\tikzstyle{quadruple}=[quadrupleline={[line width=.3mm,white] in
      [line width=.6mm,black] in
      [line width=1.2mm,white] in
      [line width=1.5mm,black]}]
\usepackage{comment}

\usepackage{arydshln}

\newcommand\arXiv[1]{\href{http://arxiv.org/abs/#1}{\nolinkurl{arXiv:#1}}}
\newcommand\MRnumber[1]{\href{http://www.ams.org/mathscinet-getitem?mr=#1}{\nolinkurl{MR#1}}}
\newcommand\DOI[1]{\href{http://dx.doi.org/#1}{\nolinkurl{DOI:#1}}}
\newcommand\MAILTO[1]{\href{mailto:#1}{\nolinkurl{#1}}}

\usepackage[colorlinks,
             linkcolor=blue,
             citecolor=green!70!black,
             pdfproducer={pdfLaTeX},
             pdfpagemode=UseNone,
             bookmarksopen=true,
             bookmarksnumbered=true]{hyperref}
\usepackage{cleveref}

\newcounter{mainthm}

\newtheorem{dummy}{Dummy}[section]

\newtheorem{lemma}[dummy]{Lemma}
\newtheorem{proposition}[dummy]{Proposition}
\newtheorem{corollary}[dummy]{Corollary}

\newtheorem{theorem}[dummy]{Theorem}
\theoremstyle{definition}
\newtheorem{definition}[dummy]{Definition}
\newtheorem{warning}[dummy]{Warning}
\newtheorem{construction}[dummy]{Construction}
\newtheorem{notation}[dummy]{Notation}

\theoremstyle{definition}

\newtheorem{rem}[dummy]{Remark}

\newtheorem{example}[dummy]{Example}

\newtheorem{proposal}[dummy]{Proposal}
\newtheorem{conjecture}[dummy]{Conjecture}

\usepackage{dsfont}
\usepackage{slashed}
\renewcommand\mathbb\mathds

\newcommand\bC{\mathbb C}

\newcommand\bR{\mathbb R}

\newcommand\Z{\mathbb Z}

\newcommand\cA{\mathcal A}
\newcommand\cB{\mathcal B}
\newcommand\cC{\mathcal C}
\newcommand\cD{\mathcal D}
\newcommand\cE{\mathcal E}

\newcommand\cG{\mathcal G}
\newcommand\cH{\mathcal H}
\newcommand\cI{\mathcal I}

\newcommand\cL{\mathcal L}
\newcommand\cM{\mathcal M}

\newcommand\cO{\mathcal O}

\newcommand\cR{\mathcal R}
\newcommand\cS{\mathcal S}
\newcommand\cT{\mathcal T}
\newcommand\cU{\mathcal U}

\newcommand\cW{\mathcal W}
\newcommand\cX{\mathcal X}
\newcommand\cY{\mathcal Y}
\newcommand\cZ{\mathcal Z}

\newcommand\rB{\mathrm B}

\newcommand\rH{\mathrm H}

\newcommand\rU{\mathrm U}

\newcommand\rZ{\mathrm Z}

\newcommand\SO{\mathrm {SO}}

\newcommand\SL{\mathrm {SL}}
\newcommand\PSL{\mathrm {PSL}}

\newcommand\pt{\mathrm{pt}}
\usepackage[mathscr]{euscript}

\DeclareMathOperator\homology{H}
\renewcommand\H{\homology}

\newcommand{\matt}[1]{{\bf \color{red} [MY: #1]}}
\newcommand{\dev}[1]{{\bf \color{blue} [DS: #1]}}

\renewcommand{\O}{\mathrm O}
\newcommand{\id}{\mathrm{id}}

\newcommand{\nbTheta}{\mathbf{n\Theta}}
\newcommand{\npbTheta}{\mathbf{(n+1)\Theta}}

\newcommand{\op}{\mathrm{op}}

\newcommand{\Bord}{\cat{Bord}}

\newcommand{\bbT}{\boldsymbol{\mathscr{T}}}
\newcommand{\bbR}{{\mathscr{R}}}

\newcommand\longto\longrightarrow
\newcommand\mono\hookrightarrow
\newcommand\epi\twoheadrightarrow

\newcommand\<\langle
\renewcommand\>\rangle
\newcommand\sminus\smallsetminus

\DeclareFontFamily{U}{min}{}
\DeclareFontShape{U}{min}{m}{n}{<-> udmj30}{}

\DeclareMathOperator\End{End}

\DeclareMathOperator\Spec{Spec}
\DeclareMathOperator\Aut{Aut}

\newcommand\Vect{\mathbf{Vect}}

\newcommand\nVect{\mathbf{nVect}}

\newcommand\nQcoh{\mathbf{nQCoh}}

\newcommand{\nCat}{\mathbf{nCat}}

\newcommand\nRep{\mathbf{nRep}}

\newcommand\Mod{\cat{Mod}}

\newcommand{\Stk}{\mathbf{Stk}}

\newcommand{\Qcoh}{\mathbf{QCoh}}

\newcommand{\Cat}{\mathbf{Cat}}

\renewcommand{\Pr}{\mathbf{Pr}}

\newcommand{\Fun}{\mathrm{Fun}}

\newcommand{\Spaces}{\infty\mathbf{Gpd}}

\DeclareMathOperator{\colim}{colim}
\let\lim\relax
\DeclareMathOperator{\lim}{lim}

\newcommand{\Sh}{\mathbf{Sh}}
\newcommand{\nSh}{\mathbf{nSh}}
\newcommand{\npSh}{\mathbf{(n+1)Sh}}

\newcommand{\Hom}{\mathrm{Hom}}
\newcommand{\Grp}{\mathbf{Grp}}

\newcommand{\Pic}{\mathcal{P}ic}
\newcommand{\Tr}{\mathrm{Tr}}

\newcommand{\Htype}{\mathbf{Htype}}

\newcommand{\fd}{\mathrm{fd}}
\newcommand{\nV}{\mathbf{n\mathcal{V}}}
\newcommand{\npV}{\mathbf{(n+1)\mathcal{V}}}

\newcommand\cat[1]{\mathbf{#1}}

\title{Gauge Theory in The Space of Theories}
\date{}

\begin{document}

\author{Andrea Antinucci}
\address{\textnormal{\url{antinucci@maths.ox.ac.uk}}, University of Oxford}

\author{Devon Stockall}
\address{\textnormal{\url{stockall@imada.sdu.dk}}, University of Southern Denmark}

\author{Matthew Yu}
\address{\textnormal{\url{yumatthew70@gmail.com}}, Institute for Advanced Study}

\begin{abstract}
We present a functorial approach for realizing gauge theories with prescribed global symmetries. Inspired by the construction of topological quantum field theories, we formulate a general gauging proposal via a gauging functor depending on only two inputs: a parameter space and a target category of theories. This perspective identifies gauge theories as a distinguished class of quantum field theories whose underlying structure is intrinsically homotopical, thereby establishing homotopy theory as a natural framework for their construction and for the systematic study of their symmetries.
At the same time, the proposal sheds light on some of the structure that the space of QFTs should possess.
To illustrate the gauging proposal, we present several nontrivial examples demonstrating that it both constructs gauge theories with prescribed symmetries and naturally predicts the emergence of non-invertible symmetries that are difficult to realize by other methods.
\end{abstract}
\maketitle
\tableofcontents

\newpage

\section{Introduction}\label{section:intro}
    In the attempt to rigorously define a quantum field theory, one is often inspired by the functorial formulation of topological quantum field theories (TQFTs), offered by Atiyah \cite{Atiyah1988}. In their definition, a TQFT is a functor $\cZ$ from a bordism category into a suitable target category. The cobordism hypothesis \cite{BaezDolan1995,LurieTFT} states that a fully extended TQFT $\cZ$ is completely determined by its value $\cZ(\pt)$ on a point.  Conversely, an object of the target category determines a TQFT only if it is fully dualizable. Physically, it means the theory can be studied by cutting it up the manifold into pieces, calculating the properties of the theory at those pieces, and being able to consistently glue the manifold back together to assemble the theory. This elucidates two facts: first, there is a ``space of TQFTs'' (the target category), which completely characterizes all TQFTs with that target.  Symmetries of a TQFT are identified with endomorphisms of the object that classifies that TQFT.  Second, this space of TQFTs is not unique -- it changes if the target category is changed.  One may capture more physically relevant properties of a TQFT by choosing a more sophisticated target. 
A simple example of such a target category is one that captures  TQFTs with infinitely many topological operators \cite{Freed:2009qp,Marin-Salvador:2025stc,Stockall:geometric,Antinucci:2024zjp, Brennan:2024fgj, Bonetti:2024cjk, Jia:2025vrj,Jia:2026vcr}, rather than only finitely many i.e. going beyond TQFTs constructed from higher fusion categories \cite{douglas2018fusion,JohnsonFreyd2022,Johnson-Freyd:2021tbq,Bhardwaj:2024xcx,Decoppet:2024htz,Decoppet:2025eic,Debray:2025kfg}.

In this work, we will similarly assume that there is a space of (not-necessarily topological) QFTs, such as in \cite{Cordova:2019jnf,Cordova:2019uob,Yu:2024jtk,Brennan:2026ira,Banerjee:2026fkv}.  We will then use this assumption to characterize symmetries of gauge theories.  This space is extremely complicated, and its general understanding is far beyond the scope of our paper. 
Gauge theories constitute a particularly tractable class of quantum field theories, as they have a nice realization in terms of starting with a global symmetry and then enacting some ``gauging procedure''.  This gauging procedure is an operation on the space of QFTs.  At the same time, gauge theories exhibit a rich variety of generalized global symmetries \cite{Gaiotto:2014kfa}, which play a central role in their classification and dynamics. This suggests organizing gauge theories according to the symmetry structures they carry, regarding theories with common symmetry data as belonging to a common family. In this work, we show how our gauging operation on the space of QFTs can recover gauge theories as well as their global symmetries.


One of our broader goals is to demonstrate that the categorical, homotopical, and geometric ideas underlying the study of TQFTs continue to provide a fruitful framework for constructing and analyzing gauge theories. In particular, the category of TQFTs may in a precise sense be regarded as a categorified algebra. This is because sums and products of theories can be made sense of in terms of sums and products of correlation functions in the constituent theories. 

The following elementary example captures the central idea of this work, which can already be formulated at the level of sets and groups. Let $\bbT$ be an abelian group.  Let $\{1,\hdots ,n\}$ be a set with $n$ elements.  A map $X_\bullet:\{1,\hdots ,n\}\to \bbT$ picks out a tuple of $n$ elements $X_i\in \bbT$.  The abelian group structure can be rephrased as giving maps
\begin{align}
    \mathrm{Fun}(\{ 1,...,n\}, \bbT)\xrightarrow{\sum} \bbT&& (X_1,\hdots ,X_n)\mapsto \sum_{i=1}^n X_i
\end{align} 
for each $n\in \mathbb{Z}_{\geq 0}$, satisfying some additional compatibility.  Since $\bbT$ is an abelian group, this is invariant under permutations of the summands: if $\sigma\in S_n=\Aut(\{1,...,n\})$ is a permutation, then $\Sigma_{i=1}^n X_i= \Sigma_{i=1}^n X_{\sigma(i)}$.  This is to say, $S_n$ acts on $\mathrm{Fun}(\{1,\hdots ,n\}, \bbT)$ by precomposing with a permutation, and the sum map factors through the following quotient by this action:
\begin{equation}
    \begin{tikzcd}[row sep=0.2cm]
    \mathrm{Fun}(\{1,\hdots ,n\}, \bbT)\ar[rr,"\sum"]\ar[dr]&& \bbT\\
    & \mathrm{Fun}(\{1,\hdots ,n\}, \bbT)/ S_n\,.\ar[ur]
    \end{tikzcd}
\end{equation}
This is true for anything that can reasonably be called a ``sum''.  If $\cX$ is a parameter space and $\int_ \cX: \mathrm{Fun}(\cX, \bbT)\to \bbT$ is a map which ``sums over $\cX$'', then it factors as
\begin{equation}
    \begin{tikzcd}[row sep=0.2cm]
    \mathrm{Fun}(\cX, \bbT)\ar[rr,"\int_\cX"]\ar[dr]&& \bbT\\
    & \mathrm{Fun}(\cX, \bbT)/ \Aut(\cX).\ar[ur]
    \end{tikzcd}
\end{equation}
In particular, if $\bbT$ is the ``space of theories'' and $\cX$ is some parameter space, then the quantum path integral, which makes these $\cX$-parameters dynamical, could reasonably be considered as a notion of sum.  The goal of this paper is to demonstrate that this simple observation explains the appearance of many symmetries in quantum field theory, as long as one takes a sufficiently refined notion of quotient.

Our reformulation offers several conceptual advantages. First, it unifies a number of constructions, hence reducing the process of gauging to only the essentials in all cases. In particular, it places global symmetries, gauge theories, and the gauging procedure itself within a common functorial framework, sharpening the relationships between these notions. We show that our gauging proposal can recover the familiar global symmetries of gauge theory, and moreover can also be used predictively, providing a systematic mechanism for identifying new symmetry structures whose realization is less transparent from conventional field-theoretic methods. Finally, this perspective suggests the minimal mathematical structure that an ambient space of QFTs should possess. Specifically, it must admit enough categorical structure to encode symmetries and support the gauging construction itself. In this sense, the existence of a gauging functor becomes a guiding principle for the mathematical organization of quantum field theories. As categorical and homotopical methods continue to develop, one expects the corresponding mathematical framework to accommodate increasingly more structure that one physically expects QFTs to have.



\subsection{Main Results}\label{subsection:mainresults}
The main result of this paper is a general framework for realizing gauge theories equipped with prescribed global symmetry. Although our approach is formulated abstractly, we will explain several concrete instantiations of our theory tailored to different classes of theories. Each form is adapted to a particular realization of gauge theories with global symmetry while remaining an instance of the same underlying formalism.

Our proposal for constructing gauge theories with symmetries involves introducing and working with the target category for $n$-dimensional theories.\footnote{When referring to the target category, we will often call it the category of ``theories'' as a shorthand.} We denote this category by $\bbT$. The objects are theories, and morphisms (and higher morphisms) are topological domain walls (and topological interfaces between topological domain walls, etc.)\footnote{Note that there may additionally be non-topological interfaces between QFTs.  We do not include them in the space of theories, since their composition is not associative, and so they do not form a higher category.}. We will posit the existence of such a space of theories, but we do not at first use many formal properties of this space. This is done to formulate a minimal, and conceptually transparent, construction of gauge theory that highlights its fundamentally homotopical nature.

The second object of importance is a parameter space $\cX$, which contains the data of the object that will be gauged, be it a group or in some cases a manifold. One way to view the parameter space $\cX$ is as a category where the objects are the points of the space, and the morphisms give rise to paths and paths between paths. Specifying the entirety of this data views $\cX$ as a $(-1)$-form symmetry \cite{Sharpe:2019ddn,Cordova:2019jnf,Cordova:2019jnf,Sharpe:2022ene,Vandermeulen:2022edk}. Accordingly, a theory with $(-1)$-form $\cX$-symmetry may be regarded as a family of theories varying over $\cX$. 
For  example, if $\cX = \rB G$ then a family of theories with $(-1)$-form $\rB G$ symmetry is the same as a theory (specified by the base point of $\rB G$) with 0-form $G$-symmetry. In general $\cX$ may not have any monoidal structure. Hence, we use the terminology of a family of theories with $(-1)$-form symmetry.
This leads to the following definition.
\begin{definition}
    The category of  \emph{$n$-dimensional theories with $(-1)$-form $\cX$-symmetry} is $\Fun(\cX,\bbT)$. 
\end{definition}


In the case when $G$ is a finite group, the gauging functor has an explicit mathematical description, which we will discuss in \S\ref{section:gaugingmap}. In the case when $G$ is continuous, or when the space $\cX$ is a continuous space (not necessarily the classifying space of a (higher-)group), we postulate the existence of such a functor. Using the gauging functor, we propose a formulation for singling out gauge theories with certain properties.

\begin{proposal}\label{proposal:gauge}
  Let $\cX$ be a space. There is a \textit{gauging functor}
   \begin{equation}
   \int_\cX:\Fun(\cX,\bbT)\longrightarrow \bbT.
   \end{equation}
    An \textit{$\cX$-gauge theory} in $n$-dimensions is an object in the target of this functor. In the case when $\cX = \rB G$ we say that the object is a $G$-gauge theory.

A gauging functor $\int_\cX$ factors uniquely as
\begin{equation}\label{eq:gauging}
    \begin{tikzcd}
        \Fun(\cX,\bbT)\ar[rr,"\int_\cX"]\ar[dr]&&\bbT\\
        &\Fun(\cX,\bbT)/\!/\Aut(\cX)\,.\ar[ur]&
    \end{tikzcd}
\end{equation}
We unpack this proposal as follows:  a family of theories with $(-1)$-form symmetry determines, and is determined by, an element $\cZ\in \Fun(\cX,\bbT)$.  From an automorphism $\varphi \in \Aut(\cX)$, one obtains a new family of theories with $(-1)$-form symmetry by precomposition
\begin{equation}
\cX\xrightarrow{\varphi}\cX\xrightarrow{\cZ}\bbT.
\end{equation}
One can view this as an $\cX$-gauge field redefinition using the automorphism $\varphi$.  This gives an action of $\Aut(\cX)$ on $\Fun(\cX,\bbT)$.  Our proposal can be restated informally as saying that ``the path integral is invariant under field redefinition''.  

\end{proposal}

For suitable choices of $\bbT$ with the structure of a category admitting limits and colimits with respect to $\pi$-finite spaces, and which retain sufficient geometric information about $\cX$, we formulate a rigorous categorical definition of the gauging functor and prove the factorization property in \eqref{eq:gauging}. This framework allows us to systematically gauge the relevant symmetries and thereby construct the associated physical theories.\footnote{The theories we construct include (absolute) pure gauge theories, as well as gauge theories coupled onto another theory in $\bbT$ which need not itself be a gauge theory e.g. a theory with matter. The ones which are pure gauge theories involve gauging $\cX$ on the trivial theory in the target $\bbT$, while gauging on another object of $\cT$ can produce more interesting gauge theories involving other fields.} 
We develop this formalism in \S\ref{section:gaugingmap}. The following are some immediate implications for gauge theories.

\begin{corollary}\label{cor:newsym}
    Given a family of theories in $\bbT$ parametrized by $\cX$, those that are fixed points under the action by $\Aut(\cX)$ exhibit global symmetry whose classifying  space is $\rB \!\Aut(\cX)$ after gauging. 
\end{corollary}

\begin{lemma}\label{lem:autBG}
Let $G$ be a group stack.  There is an equivalence $\Aut(\rB G)\simeq \Aut_{\Grp}(G)/\!/ G$, where the right hand side is the quotient by the conjugation action.  
\end{lemma}

The lemma implies there  is a monoidal functor $\rB \rZ(G)\to \Aut_{\Grp}(G)/\! /G \simeq \Aut(\rB G)$, since the identity $\id_G:G\to G$ is fixed under the action of $\rZ(G)$. 

\begin{proof}
There is a fiber sequence $\Aut_{\Stk_{\pt/}}(\rB G)\to \Aut(\rB G)\to \Hom_{\Stk}(\pt,\rB G)$.  Informally, this says that a pointed automorphism of $\rB G$ is an automorphism $F:\rB G\to \rB G$, together with an identification $F(\pt)\simeq \pt$.  There is an equivalence $\Hom_{\Stk}(\pt, \rB G)\simeq \rB G$, and since delooping is a fully faithful functor $\Grp\to \Stk_{\pt/}$, we obtain an equivalence $\Aut_{\Stk_{\pt/}}(\rB G)\simeq \Aut_{\Grp}(G)$.  This gives the fiber sequence $\Aut_{\Grp}(G)\to \Aut(\rB G)\to \rB G$.  That is, $\Aut_{\Grp}(G)$ is a principal $G$-bundle over $\Aut(\rB G)$, and so $\Aut(\rB G)\simeq \Aut_{\Grp}(G)/\!/ G$. 
\end{proof}

\begin{corollary}\label{cor:fixedpoint}
    Let $\cX = \rB ^i G$, $i=1,2,...$, with $G=A$ Abelian if $i>1$. Then the fixed point theories have $\rZ(G)$ $i$-form symmetry.
\end{corollary}

The consequence of this corollary is that for every $(i-1)$-form $G$ symmetry, the fixed point theories have a $\rZ(G)$ symmetry which is in an extra degree higher. 

\begin{proof}
We first consider the case $i=1$.  The previous Corollary and Lemma give 0-form $\Aut(\rB G)$-symmetry, which restricts to a 1-form $\rZ(G)$ symmetry along the map $\rB \rZ(G)\to \Aut(\rB G)$. 

We now consider the cases for $i>1$.  Here, $G$ is an abelian group, and $\rB^{i-1}G$ is also an abelian group stack.  Applying the previous Corollary and Lemma with $\widetilde{G}=\rB^{i-1} G$, we see that the fixed point theories have $0$-form $\Aut(\rB^i G)$ symmetry, which restricts to an $i$-form $G$-symmetry along the map $\rB^{i}\rZ(G)\simeq \rB \rZ(\rB^{i-1} G)\to \Aut(\rB^i G)$.

\end{proof}

\begin{corollary}\label{cor:highergroup}
    Let $A$ be an abelian group, and $G$ a group. Suppose that $\cX$ is constructed via the following extension:
    \begin{equation}\label{eq:postnikov}
     \rB A \rightarrow  \cX\rightarrow G.
\end{equation}
Theories in $\Fun(\cX,\bbT)$ that are  fixed under the action of $\Aut(\cX)$ have a 2-group symmetry classified by the extension of spaces $\rB^2 A\to \rB G$, upon gauging.
\end{corollary}

\begin{rem}
    We could generalize  Corollary \ref{cor:highergroup} to apply for theories with $n$-group symmetry, though we will not discuss any physically relevant examples in this paper as they seem to be more contrived. This is done as follows: let $A_i$ for $i=0,1,\ldots,n-2$ be a set of abelian groups, and let $G_1$ and $G_2$ be groups. Suppose that $\cX$ is constructed as a Postnikov tower by the following extension of spaces:
    \begin{equation}\label{eq:postnikov}
    \cX:=\rB^n A_0\rightarrow \rB^{n-1} A_1 \rightarrow \ldots \rightarrow \rB^{2} A_{n-2} \rightarrow \rB G_1 \rightarrow G_{2}.
\end{equation}
 The process of gauging a Postnikov tower $\cX$ in Equation \eqref{eq:postnikov} involves first gauging the groups in higher homotopy degree.  The dual symmetry is given by a space that is assembled as a Whitehead tower. This is defined as a sequence of spaces associated to a space $\mathcal{Y}$:
\begin{equation}
     \ldots \rightarrow \cS_n\rightarrow\cS_{n-1} \rightarrow \ldots \rightarrow \cS_1 \rightarrow \cS_0 \rightarrow \mathcal{Y}\,,
\end{equation}
where the space $\cS_n$ is a $n$-connected space,  i.e. its homotopy groups $\pi_i$ vanish for $i \leq n$, and $\cS_n\to \cS_{n-1}$ induces an isomorphism on $\pi_i$ for $i >n$.  Furthermore, $\cS_n$ is the fiber of the map $
d_n:\cS_{n-1} \to K(\pi_n(\mathcal{Y}),n)$. This construction 
 assembles the total space by including spaces which are less connected, which introduces lower homotopy groups at each level. In particular,  the sequence 
\begin{equation}
  \cS_n  \rightarrow \cS_{n-1} \rightarrow K(\pi_n(\mathcal{Y}),n)
\end{equation} 
  implies that one obtains $\cS_n$ by truncating the bottom layer of $\cS_{n-1}$ given by $K(\pi_n(\mathcal{Y}),n)$. 
 The notion of a Whitehead tower \cite{Whitehead1952FiberSpaces} is dual to the Postnikov tower: in particular the Whitehead tower offers a factorization of the morphism $\pt \to \cY$ by a tower, that has fewer and fewer homotopy groups as the degree rises. On the other hand,  the Postnikov tower factorizes a map $\mathfrak \cX \rightarrow \pt$ into a sequence of attachments where at each layer $\cX_{n-1}$ we want to attach a space with one more homotopy group, so that the total space $\cX_n$ is an extension 
\begin{equation}
   K(\pi_{n}(\mathfrak \cX),n) \rightarrow \cX_n \rightarrow \cX_{n-1}\,.
\end{equation}
\end{rem}

Finally, to demonstrate explicitly that the gauging proposal recovers the non-invertible symmetries of particular gauge theories, we give two realizations of Proposal \ref{proposal:gauge}. In \S\ref{subsub:SPTs} we explain how the space of theories can accommodate SPTs for $\cX$, and how to understand gauging $\cX$ in the presence of an SPT.
In \S\ref{subsub:defects} we explain how to obtain, upon gauging $\cX$, theories with particular defect insertions. This enrichment is crucial to be able to understand how non-invertible categorical symmetries are realized in theories obtained by our gauging procedure. In fact, the intuitive idea is that most categorical symmetries in $d>2$ are ordinary symmetries of the locally defined theory, broken by the presence of defects.

\subsection{Outline}\label{subsection:outline}
This work is dedicated to justifying Proposal \ref{proposal:gauge} along with its refinements with a series of examples.  The appeal of this approach to symmetries of gauge theories lies in its flexibility: it is largely agnostic to what the category $\bbT$ and the gauging functor $\int_\cX$ actually are.\footnote{It is agnostic even to the structure of category taken: it applies just as well to geometric categories, which are necessary to obtain continuous symmetries.} Nonetheless, we will find that many of the known symmetries of gauge theory can be recovered from the category $\Fun(\cX,\bbT)/\!/\Aut(\cX)$ even at this level of generality.

The remainder of this paper is organized as follows. In \S\ref{section:prelim}, we review the background required to understand the main results and discuss the motivation for our proposal. In \S\ref{section:examples}, we present a range of examples demonstrating how Proposal \ref{proposal:gauge} recovers the global symmetries of numerous physically relevant theories. In particular,
\begin{itemize}
  \item In \S\ref{subsection:EM}: we discuss how to recover the standard electric and magnetic symmetries of $G$-gauge theory.
    \item In \S\ref{subsection:2dQED}: we discuss how gauging a $(-1)$-form $\rU(1)$-symmetry gives a $0$-form $\rU(1)$-symmetry at the massless point in the space of QED theories. We give a nontrivial realization of this $\rU(1)$-symmetry through the ABJ anomaly.
       \item In \S\ref{subsection:sigma}: we explain how the gauging proposal can be used to construct non-linear $\sigma$-models with a specified target space. Since we have given a unified language to talk about gauging in terms of $(-1)$-form symmetries, gauging a manifold becomes a straightforward generalization. We also explain how anomalies of $\sigma$-models can be captured.
          \item In \S \ref{subsection:2group}: we explain how a theory with 2-group global symmetry is realized from the gauging proposal.
         \item In \S\ref{subsection:CS}: we show how both abelian Chern-Simons theory with its \(1\)-form symmetry and BF theory arise from our construction. This example also highlights a key theme of the paper: although many gauge theories are naturally realized as absolute theories, Chern-Simons theory carries additional anomaly data that is not captured by the basic gauging procedure. As a result, it occupies a distinguished position among gauge theories and is most naturally understood as a relative theory.
             \item In \S\ref{subsection:axionmaxwell}: we discuss axion Maxwell theory. In this example we also explain how the  non-invertible symmetries labeled by $\mathbb{Q}/\Z$ naturally fit into the gauging proposal when defects are included in the target category.
       \item In \S\ref{subsection:electrodynamics}: we recover the 0-form $\SL(2,\Z)$ symmetry in non-linear scalar electrodynamics from gauging on the parameter space of theories. We also explain how to predict the existence of non-invertible symmetries, in a way that is similar to how we realize non-invertible symmetries in \S\ref{subsection:axionmaxwell}. 
         
\end{itemize}
In \S\ref{section:gaugingmap} we specify to when the target $\bbT$ is an actual category with certain mathematically well defined properties. In this case the gauging functor has a  precise meaning, and we prove that it factorizes. In Appendix \ref{appendix:Chernsimons} we discuss why general Chern-Simons theories fall outside of the gauging proposal, as well as the reason why other families of gauge theories are not captured by the gauging proposal.
\section{Preliminaries}\label{section:prelim}

 \subsection{TQFTs in a Space of Theories}\label{subsection:TQFTs}

The gauging principle, viewed as a means of identifying gauge theories within the broader space of quantum field theories, admits a particularly natural formulation in the topological setting. By the cobordism hypothesis, fully extended TQFTs are classified by fully dualizable objects in a suitable symmetric monoidal higher category, which therefore serves as a moduli space of such theories.
In this section, we review the necessary background on TQFTs, which will clarify the statements of \S\ref{subsection:mainresults}.

 Let $\cC$ be a symmetric monoidal $(\infty,n)$-category and let $\Bord^{\mathrm{fr}}_{n}$ denote the symmetric monoidal $(\infty,n)$ category whose $i$-morphisms are framed $i$-dimensional bordisms, for $0\leq i \leq n$, and the monoidal structure given by disjoint union.
The cobordism hypothesis states that $\Bord^{\mathrm{fr}}_{n}$ is a free symmetric monoidal $(\infty,n)$-category with duals generated by one object. An $n$-dimensional framed  fully extended $\cC$-valued TQFT is  an object in 
$$\Fun^{E_\infty, \mathrm{lax}}(\Bord^{\mathrm{fr}}_{n},\cC^{})\simeq \cC^{\fd}$$
where $\cC^{\mathrm{fd}}\subset \cC$ is a subcategory on those objects that are dualizable and $i$-morphisms for $1\leq i \leq n-1$ that are adjointable.  This means that a fully extended TQFT is defined by the $n$-vector space of states, or in other words, what $\cZ$ assigns to the point.

\begin{example}
      An $n$-dimensional framed \textit{linear} fully extended TQFT, for $n\leq 3$,  is a symmetric monoidal functor $$\cZ:\Bord^{\mathrm{fr}}_{n}\to \nVect^{\fd}_\bC.$$ The category $\nVect^{\fd}_\bC=\Mod^{\mathrm{ss}}_{\mathbf{(n-1)Vect}^{\fd}_\bC}$ is defined inductively by taking the category of finite semisimple modules, and is the Morita category of multifusion $(n-2)$-categories. One feature to note is that $\nVect^{\fd}_\bC$ is constructed in an inductive way to have only fully dualizable objects. Hence fusion categories are a natural kind of category to define fully extended TQFTs, which is the reason for their use in studying topological phases, and finite categorical symmetries.
 \end{example}

 The cobordism hypothesis also offers a way of classifying invertible TQFTs, which are crucial for understanding anomalies. We consider the Picard groupoid completion $\overline{\Bord^{\mathrm{fr}}_n}$ obtained by
formally adjoining inverses for every object and morphism. On the target side, we furthermore consider $\Pic(\cC)$ constructed by removing the non-invertible
objects and morphisms from $\cC$. Then invertible framed $n$-dimensional $\cC$-valued TQFTs are given by 
\begin{equation}
    \Fun^{E_\infty, \mathrm{lax}}(\overline{\Bord^{\mathrm{fr}}_n},\Pic(\cC^{})) \simeq \Pic(\cC)\,.
\end{equation}

\begin{rem}
    In the case above, the homotopy type of the domain is given by the Madsen-Tillmann spectrum $MT\mathrm{fr}$, of framed manifolds.  The classification of framed invertible TQFTs by \cite{Freed:2016rqq} uses the framed cobordism groups, in which case the authors use the universal target $I_{\mathbb C^\times}$ for invertible TQFTs. This spectrum is universal in the sense that for any $\Pic(\cC)$ we choose to use, there is a map to $I_\mathbb{C^\times}$.
\end{rem}

Given the discussion thus far, a natural upgrade is to consider $n$-dimensional TQFTs with 0-form global $G$-symmetry.

\begin{definition}
    Let $G$ be a group.  Let $\rB G$ denote its \emph{delooping}: the groupoid with a single object, denoted by $\pt\in \rB G$, and morphisms given by $\Hom_{\rB G}(\pt,\pt)\simeq G$.  If $G$ is abelian, this construction can be iterated to give an $i$-groupoid $\rB^iG$. 
\end{definition}
Given this definition, the collection of theories with $G$ symmetry is given by the category of functors $\Fun(\rB G, \nVect_\bC^{\mathrm{fd}})$ where a functor $F:\rB G\to \nVect_\bC^{\mathrm{fd}}$ assigns to the point in $\rB G$ a theory $F(\pt)\in \nVect_\bC^{\mathrm{fd}}$, and, for each $g\in G$, a codimension-1 defect $F(g)$ from this theory to itself.  Functoriality imposes that fusion of the defects agrees with group multiplication $F(g)F(h)\simeq F(gh)$, hence forming the basis of our proposal. In the physically relevant cases, the theories we consider are typically not framed, but instead carry an orientation or spin structure. The cobordism hypothesis admits a natural extension that incorporates such tangential structures, which we state in the following theorem.

\begin{theorem}[{\cite[Theorem 2.4.26]{LurieTFT}}]\label{thm:lurietheorem}
    Let $\cC$ be a symmetric monoidal $(\infty,n)$-category with duals, and let $\xi: H\to \O(n)$ be a continuous group homomorphism. There is a canonical equivalence of $(\infty,n)$-categories
    \begin{equation}
        \Fun^{E_\infty,\mathrm{lax}}(\Bord^H_n,\cC ) \rightarrow (\cC^{\fd})^{hH}\,,
    \end{equation}
    where $\cC^\fd$ is  the subcategory of fully dualizable objects in $\cC$, and $hH$ means taking homotopy $H$-fixed points.
\end{theorem}

\begin{rem}\label{rem:HInvertible}
    Similarly, invertible $n$-dimensional TQFTs with $H$-structure are given by 
\begin{equation}
    \Fun^{E_{\infty}, \mathrm{lax}}(\overline{\Bord^{{H}}_n},\Pic(\cC^{})) \simeq \Pic(\cC)^{hH}\,.
\end{equation}
From the point of view of the universal target, invertible TQFTs with $H$-structure are maps from the Madsen-Tillmann spectrum $MTH$ to $I_{\mathbb{C}^\times}$, which means that  cobordism groups with $H$-structure classify these theories \cite{Kapustin:2014tfa,Kapustin:2014dxa,Kapustin:2015uma}.
\end{rem}

\subsection{Homotopy Quotients}
The last ingredient we need for Proposal \ref{proposal:gauge} is the quotient.  When a $G$-action is not free, the naïve quotient forgets information that is present before quotienting.  To remedy this, we would like to keep track of redundancies at fixed points of the action.  For this reason, we instead consider the \textit{homotopy quotient}.  

To provide intuition, we will first demonstrate this construction in the simple case of a group acting on a set.  Let $G$ be a group, and let $S$ be a set equipped with $G$-action.  We can define a category $S/\!/ G$ whose objects are given by elements $x\in S$, and, for $x,y\in S$, the set of morphisms is
\begin{equation}
    \hom_{S/\!/ G}(x,y):= \{g\in G: gx= y\}. 
\end{equation}
The composition of morphisms is given by group multiplication.  Notice that every morphism in this category is invertible, so it is really a groupoid.  In this sense, $S/\!/G$ is also called the \emph{action groupoid}.  We notice that two objects $x,y\in S/\!/ G$ are isomorphic if and only if there is $g\in G$ such that $gx=y$.  That is, two objects are isomorphic if and only if they are in the same orbit: the isomorphism classes of $S/\!/ G$ agree with elements of the ordinary quotient $S/G$.  However, $S/\!/ G$ carries some additional information about redundancies, in the sense that
\begin{align}
g\in \hom_{S/\!/ G}(x,x) \iff  gx=x\,.
\end{align}
Hence, $\hom_{S/\!/G}(x,x)$ is exactly the \emph{stabilizer} of $x$.  In particular, $x$ is a fixed point of the $G$ action if and only if $\hom_{S/\! /G}(x,x)=G$.  This fixed point data can also be encoded by a ($G$-equivariant) functor $\rB G\to S/\!/ G$.  

\begin{definition}
    Let $\cC$ be a category with a $G$-action.  This is equivalently encoded by a functor $\phi:\rB G\to \Cat$ with $\phi(\pt)\simeq \cC$.  The \emph{homotopy quotient} of this $G$-action is the homotopy colimit $\cC/\!/ G:= \colim_{\rB G} \phi$\,. 
\end{definition}
    We apply this definition to the category $\Fun(\cX,\bbT)$, whose objects are families of theories parametrized by $\cX$, or equivalently $\bbT$-valued local systems on $\cX$. The quotient $\Fun(\cX,\bbT)/\!/\Aut(\cX)$ has objects which are functors $F:\cX \to \bbT$.  For two parameterized families of theories $F,H\in \Fun(\cX ,\bbT)$, morphisms in $\Fun(\cX, \bbT)/\!/ \Aut(\cX)$ are given informally by pairs of an automorphism and a natural transformation  
    \begin{equation}
        \hom_{\Fun(\cX, \bbT)/\!/ \Aut(\cX)}(F,H)=\{(\sigma, \eta): \sigma \in \Aut(\cX),\, \eta\in \hom_{\Fun(\cX, \bbT)}(F\circ \sigma,H)\}. 
    \end{equation}
   This is to say, for each $\sigma\in \Aut(\cX)$ with $F \circ \sigma \simeq H$, we freely glue an additional isomorphism into $\Fun(\cX, \bbT)$.  The other morphisms are obtained by composing these new morphisms with morphisms that were already present.  
   
   In particular, if $F\in \Fun(\cX, \bbT)$, then we have glued in an additional copy of the stabilizer of $F$, which acts as automorphisms of $F\in \Fun(\cX, \bbT)/\!/ \Aut(\cX)$.  Roughly, if a family of theories $F$ is invariant under some reparameterization of $\cX$, then that reparameterization should act as a symmetry of the theory after path integrating.  

    \begin{example}
    Let $\cS:G\to \bbT$ be a family of theories parametrized by a continuous group $G$.  This is a $(-1)$-form $G$-symmetry.  If $\cS$ is fixed by the automorphisms of $G$, then its stabilizer is all of $\Aut(G)$.  This gives an action of $\Aut(G)$ on $\cS\in \Fun(G, \bbT)/\!/ \Aut(G)$.  But this is just a 0-form $\Aut(G)$-symmetry.  To summarize, every $\Aut(G)$-fixed point gets an additional $0$-form $\Aut(G)$ symmetry after gauging the $(-1)$-form.  More generally, every $G$-parameterized family of theories $\cS$ gets an additional $0$-form $\mathrm{Stab}_{\Aut(G)}(\cS)$-symmetry after gauging the $(-1)$-form $G$-symmetry.
    
    One can generalize this argument for $i$-form symmetries $A$.  If $\cS:\rB^{i+1} A\to \bbT$ is a theory with $i$-form $A$-symmetry, then it gets an additional $0$-form $\mathrm{Stab}_{\Aut(\rB^{i+1}A)}(\cS)$-symmetry after gauging the $i$-form $A$-symmetry.  In particular, if $\cS$ is fixed under the $\Aut(\rB^{i+1} A)$-action, then it gets an additional $\Aut(\rB^{i+1}A)$ symmetry. This explains Corollary \ref{cor:newsym}. 
    \end{example} 
  
\section{Constructing Gauge Theories}\label{section:examples}
We now present a range of examples of gauge theories that can be realized within the framework of Proposal \ref{proposal:gauge}, and we recover their associated global (potentially non-invertible) symmetries, as predicted by the proposal. 

We hope that this section provides a bridge between the physics and mathematics audiences. On the one hand, we show that the garden-variety gauge theories admit a unified construction that correctly captures their symmetries and can also be used to predict new ones with ease. On the other hand, we demonstrate that although the gauging proposal is formal in its inputs, that its predicted symmetries can in fact be realized concretely in field-theoretic terms.

\begin{notation}
   We will not give a precise definition for quantum field theory in general. In all of the examples that follow, whenever we use the term ``theory'', we will always mean the partition function, with arbitrary insertions, which is obtained as a path integral of the exponentiated action. 
\end{notation}

\subsection{Electric and Magnetic Symmetry in Pure Gauge Theory}\label{subsection:EM}
We begin by discussing electric and magnetic symmetries in pure gauge theory, since these provide the simplest examples to analyze. 

In \cite{Stockall:geometric} the authors gave a purely categorical realization of the symmetry operators of \textit{flat} continuous $G$-gauge theory, using methods from topological field theory. These theories contain a collection of symmetry operators, given by:
\begin{itemize}
    \item codimension-$2$ symmetries implemented by Gukov-Witten operators \cite{Gukov:2006jk}, labeled by conjugacy classes of $G$.
    \item $1$-dimensional topological Wilson lines labeled by representations of $G$ (which are $(d-2)$-form symmetries).  
\end{itemize}
The topological operators that implement the two symmetries link with each other in the case of flat $G$-gauge theory, where the topological Wilson lines should be thought of as  the generators of the dual symmetry coming from gauging $G$, and the Gukov-Witten operators generate the electric symmetry.  

When the connections for $G$ are not flat, which happens when we dynamically gauge $G$, then we are led to pure Yang–Mills theory with action:
\begin{equation}
    S = \frac{1}{2g^2 }\int_{X_d} \Tr \left( \,f \wedge \star f\,\right) .
\end{equation}
In contrast to flat $G$-gauge theory, dynamical gauge theory famously has a $\rZ(G)$ 1-form symmetry that cannot be identified in a canonical way through studying boundary conditions of the bulk TQFT, see \cite[Section 4.2.1]{Stockall:geometric}. To be precise, it does  not arise from imposing a Neumann boundary condition on the bulk TQFT like how the $(d-2)$-form symmetries of flat $G$-gauge theory arise.
Moreover, this theory contains genuine ’t Hooft (monopoles) operators, charged under a $(d-3)$-form magnetic symmetry with group $\widehat{\pi_1(G)}$, reflecting the nontrivial curvature of the connection. 

By using Proposal \ref{proposal:gauge}, we can now successfully explain how both of these symmetries are recovered. Consider the trivial theory in  the space of theories $\bbT$, over $\rB G$.
The trivial theory is fixed under the $G$ action which acts non-faithfully, and thus by Corollary \ref{cor:fixedpoint} gauging $G$ on the trivial theory results in a gauge theory with $\rZ(G)$ 1-form symmetry.

\begin{rem}
   For the moment, we leave the target category $\bbT$ intentionally undefined, as well as the precise structure it is required to carry. Whatever its eventual realization is, it must be sufficiently rich for Proposal~\ref{proposal:gauge} to be meaningful when $G$ is a Lie group. We leave out these technical considerations because the conceptual ideas developed here do not depend on a particular choice of $\bbT$. In \S\ref{section:gaugingmap}, we provide a concrete mathematical model for the target category in the setting when $G$ is considered as an algebraic group.
\end{rem}

In the gauge theory, the charged operators under $\rZ(G)$ naturally depend on a linearization, which for quantum theories is a result of the target category having a linear structure. The linearization with respect to $\rZ(G) $ gives the characters for the center symmetry. The objects in the theory labeled by the characters are 1-dimensional, since $\rZ(G)$ is a 1-form symmetry. Thus we can see that the theory should have Wilson lines, which are charged objects under the 1-form symmetry.

The 't Hooft operators for $G$-gauge theory can be recovered by the procedure we describe in \S \ref{subsub:defects}, Proposition \ref{prop:End}. The magnetic symmetry, which is the Pontryagin dual group of $\pi_1(G)$ that acts on 't Hooft operators, will be a consequence of the linearization. As expected, this is the ``dual'' of what happens for the electric symmetry, which does not depend on a linearization.

\subsection{U(1) Symmetry in (1+1)d QED}\label{subsection:2dQED}
Consider a $\rU(1)$ gauge theory in (1+1)d with a single Dirac fermion $\Psi$ of charge 1. This is also known as the massive Schwinger model \cite{Schwinger:1962tp,Coleman:1976uz}, with action given by:
\begin{equation}
    S=\int _{X_2} \left(\frac{1}{2e^2}f\wedge \star f + i\overline{\Psi}\slashed{D} _a \Psi +m \overline{\Psi}\Psi +\frac{i \theta}{2\pi}f\right) \ .
\end{equation}
We will show that the space of such theories naturally carries a \(\rU(1)\) \((-1)\)-form symmetry; see \cite{Aloni:2024jpb,Robbins:2025urk} for other applications. Gauging this \((-1)\)-form symmetry causes the massless theory at the fixed point of the \(\rU(1)\)-action to develop an ordinary \(0\)-form \(\rU(1)\) global symmetry. This furnishes a concrete application of Corollary~\ref{cor:newsym}. While the corollary predicts the existence of the symmetry on abstract grounds, the mechanism by which the symmetry is realized in the theory can be considerably more subtle. A key advantage of the ``external perspective'' on gauge theories developed in this paper is that it allows one to anticipate their symmetries from the outset.

We start with the massless case $m=0$ and  analyzing the classical theory. We notice two facts:
\begin{enumerate}
    \item There is one circle valued parameter $\theta \in [0,2\pi)$. Thus there is a $\rU(1)$ family of classical theories.
    \item The classical action has a continuous chiral symmetry $\rU(1)_A$ that rotates the two chiralities of $\Psi$ with opposite phases, or equivalently acts as:
\begin{equation}
    \rU(1)_A : \Psi \mapsto  e^{i\alpha \gamma _3}\Psi\,,
\end{equation}
where $\gamma _3 =-\gamma_0\gamma _1=\sigma ^3$ is the Pauli matrix.
\end{enumerate} 
Quantum mechanically, neither the above points are true. The presence of the ABJ anomaly breaks the $\rU(1)_A$ symmetry. While the action is invariant under this symmetry, the fermionic path integral measure is not, and picks up a phase
\begin{equation}
    D\Psi \mapsto D\Psi e^{i \int _{X_2} 2\alpha \frac{f}{2\pi}} \ .
\end{equation}
We present the phase in this form to emphasize that it is valid even when $\alpha$ is a space-time dependent phase. Furthermore, we notice that $\alpha=\pi$ corresponds to fermion parity and leaves the path integral measure invariant, hence remains a true global symmetry in the quantum theory.

As is typical in the quantum theory, field redefinitions in path integral also redefine the parameters of the action.  The field redefinition $\Psi \mapsto e^{i\alpha \gamma_3} \Psi$ in the path integral induces the shift
\begin{equation}
    \theta \mapsto \theta +2\alpha \ .
\end{equation}
Therefore $\theta$ is not a physical parameter of the quantum massless theory, and the $\rU(1)$ family of classical theories is really a single point quantum mechanically.  This is an example of a \textit{duality}, as the theories at $\theta$ and $\theta'$ are quantum equivalent, being related by a change of variable in the path integral. This is because the equivalence for quantum  theories involves a non-trivial map of observables. This can be precisely stated  at the level of correlation functions. For two theories at $\theta$ and $\theta'$ we would like for all $n$-point functions to coincide: 
\begin{equation}\label{eq:duality theta}
    \langle \cO _1(x_1) \cdots \cO_n(x_n) \rangle _\theta =  \langle \cO ' _1(x_1) \cdots \cO '_n(x_n) \rangle _{\theta '} \ .\footnote{For instance if $\cO_i =\Psi$, then $\cO_i' =e^{\frac{i}{2}(\theta-\theta ') \gamma _3} \Psi$ suffices.}
\end{equation}
As an appetizer of what will come, notice that the relation in \eqref{eq:duality theta} makes it clear that the $U(1)_A$ is restored in the quantum theory if we make $\theta$ dynamical\footnote{There are two ways of doing that, the \emph{flat way} and the \emph{dynamical way}. In the first we integrate over all constant configurations of $\theta$, while in the second we (path) integrate over all configurations. In this second scenario it makes sense to further add a kinetic term $R^2 d\theta \wedge \star d\theta$. Notice that in the flat way $\theta$ is just a Lagrange multiplier enforcing $\int \frac{f}{2\pi}=0$. Namely it projects into the trivial instanton sector, where clearly $\rU(1)_A$ is a symmetry.}.

Let us now consider $m\neq 0$, in which case $\rU(1)_A$ is now absent already at the classical level due to $\overline{\Psi} \Psi \mapsto  \overline{\Psi} e^{2i\alpha \gamma _3}\Psi$. At this point it is useful to consider a more general mass term
\begin{equation}
    m\overline{\Psi}\Psi +im_3 \overline{\Psi}\gamma _3\Psi \,
\end{equation}
with the property that under the chiral rotation the two masses change according to
\begin{equation}
    m \mapsto m \cos (2\alpha)-m_3\sin (2\alpha) \ , \ \ \ \ \ m_3\mapsto m_3\cos (2\alpha)+m\sin(2\alpha) \ .
\end{equation}
We combine the two masses into a \emph{complex mass} $M=m+im_3$, which transforms under chiral rotation as 
\begin{equation}
    M\mapsto e^{2i\alpha} M \ .
\end{equation}
Repeating the analysis above, the classical theory has two parameters, $M\in \bC$, $\theta \in \rU(1)$, but the simultaneous action
\begin{equation}
M\mapsto e^{2i\alpha}M \ ,  \ \ \ \theta\mapsto \theta + 2\alpha    
\end{equation}
produces a quantum dual theory, related to the original one by a change of variable $\Psi \mapsto e^{-i\alpha \gamma _3}\Psi$ in the path integral. Therefore, the true parameter space is 
\begin{equation}
 \cM=   \frac{\bC\times \rU(1)}{\rU(1)}=\bC \ .
\end{equation}
We can thus choose to use the physical parameter $\overline{M}=Me^{-i\theta}$, which is duality invariant. To fit with Proposal \ref{proposal:gauge}, we take the target for the space of massive Schwinger theories to be given by the parameter space $\bbT = \mathcal{M}$. This  space has a $\rU(1)$ action, that can be identified with the shift of $\theta$. This can be thought of as a $\rU(1)$ $(-1)$-form symmetry.  We can couple the $(-1)$-form symmetry
 to a 0-form background field, by simply making $\theta$ into a space-time dependent field $\theta(x)$. We can also add a kinetic term for $\theta(x)$:
 \begin{equation}
    R^2 d\theta \wedge \star d\theta\,.
 \end{equation}
 Gauging promotes $\theta(x)$ to a dynamical variable, over which we integrate in the path integral. 

 \begin{rem}
     The gauging operation produces a dual (magnetic) symmetry, that is
\begin{itemize}
    \item A $2-(-1)-2=1$ form symmetry given by $\rU(1)^\vee\cong \mathbb{Z}$, if the gauging is flat, namely we integrate only over constant $\theta$. In this case the topological operators are $V_n(x)=e^{in\theta(x)}$, which are local operators labeled by an element $n\in \mathbb{Z}$.
    \item A $2-(-1)-3=0$ form symmetry given by $\rU(1)$, if the gauging is dynamical, namely we integrate over all possible configurations of $\theta(x)$. Now $V_n(x)$ are no longer topological, but we have the operator $U_\beta(\gamma)=e^{i\beta \int _\gamma \frac{d\theta}{2\pi}}$.
\end{itemize}
 \end{rem}

  After gauging the $(-1)$-form $\rU(1)$ symmetry we end up with a new family of theories 
parametrized by the quotient $\cM/\!/\rU(1) \cong \bR_{\geq 0}$. The key observation is the following. The $\rU(1)$ action on the parameter space $\cM$ has a fixed point, the origin, which becomes a singular point in the gauged family. At this point we have an enhanced 0-form symmetry $\rU(1)$, which can be seen from the action
\begin{equation}
    S=\int _{X_2} \left(\frac{1}{2e^2}f\wedge \star f + i\overline{\Psi}\slashed{D} _a \Psi +\frac{i \theta}{2\pi}f\right) \ .\end{equation}
    We note that the path integral is invariant under 
    \begin{equation}
        \Psi (x) \mapsto e^{i\alpha \gamma _3}\Psi(x) \ , \ \ \  \ \theta (x) \mapsto \theta (x)-2\alpha \ .
    \end{equation}
and this is a consequence of the ABJ anomaly. While in the ``pre-gauged'' theory the transformation spoils a symmetry of the classical theory, in the gauged theory it is responsible for the presence of a quantum symmetry that is absent at the classical level. 

    The simplest gauge invariant local operators charged under $\rU(1)$ are  the vertex operators $V_n(x)=e^{in\theta (x)}$, in the 1-dimensional complex representation of charge $2n$. On the other hand the two fermion bilinears $B(x)=\overline{\Psi}(x)\Psi(x)$ and $B_3(x)=i\overline{\Psi}(x)\gamma_3\Psi(x)$ assemble into a real 2-dimensional representation acting on $\vec{B}(x)=(B(x) \, , \, B_3(x))^T$\,.

    To better understand why this symmetry arises, let us consider the analogy with gauging an ordinary 0-form global symmetry $G$, producing a $G$-gauge theory. If $G$ acts non-faithfully, with $H\subset G$ the trivially acting subgroup, then the $G$-gauge theory has 1-form center symmetry $\rZ(H)$ by Corollary \ref{cor:fixedpoint}.
    The gauge theory has Wilson line operators $W_R(\gamma)$ labeled by representations $R$ of $G$, and can in general be cut-open on point operators in the same representation of $G$.  The triviality of $H$ means that there are no point operators in non-trivial representations of $\rZ(H)$. Therefore $W_R(\gamma)$ cannot be terminated if $R$ induces a non-trivial representation of $\rZ(H)$, and we can meaningfully assign this line operator a charge. The $\rU(1)$ 0-form symmetry above at the origin of $\cM$ is completely analogous to $\rZ(H)$: at $\overline{M}=0\in \cM$ the gauged $(-1)$-form symmetry acts trivially, hence we obtain a center 0-form symmetry that assigns charge to the ``Wilson-points'' of the gauge field, namely $V_n(x)=e^{in\theta(x)}$.

\subsection{$\sigma$-Models From Gauging Spaces}\label{subsection:sigma}

In this section we describe how our gauging prescription can be used to produce non-linear $\sigma$-models with the target space $\cX$. What makes this example different than the other ones we have presented so far is that $\cX$ is not just a homotopy type but is equipped with a Riemannian metric $g$. Furthermore $\cX$ is not the classifying space of any $n$-form symmetry and hence need not have a monoidal structure. Our setup allows $\bbT$ to be the space of $n$-dimensional theories, on which we gauge $\cX$ thought of as a $(-1)$-form symmetry on the trivial $n$-dimensional theory. Before constructing the $\sigma$-models, we need to expand on how the target space of theories allows for stacking by SPTs and metrics for $\cX$. We then explain how to gauge in the presence of defect insertions in \S\ref{subsub:defects}, and what types of operators and symmetries the defects give rise to in the gauge theory.  The techniques presented therein will also be used in later examples.

\subsubsection{Gauging with SPTs}\label{subsub:SPTs}

We now turn to a refinement of Proposal \ref{proposal:gauge} which gives a transparent way to see how the gauging construction accommodates a broader class of gauge theories.  We stress that what is presented here does not add extra data that was not already in the space of theories $\bbT$, or in the gauging proposal. 
In many physical situations, the parameter space $\cX$ is not just considered as a homotopy type but is accompanied by additional geometric or topological information. A basic example is the presence of SPT phases associated with $\cX$, or metrics on $\cX$. Because SPTs and metrics influence the gauging procedure, they should somehow be reflected in our gauging formalism. The next set of results explains how this information is already encapsulated by the target theory.

Let $\bbR$ denote the classifying space of Riemannian metrics, and $\bbR(\cX)$ the space of maps from $\cX$ to $\bbR$. Furthermore let $\Pic(\bbT)$ denote the classifying space of anomalies, given that  $\bbT$ has the data of some linearization, in particular $\Pic(\bbT)$ can be some finite groupoid that represents a cohomology theory.
Then, $\Pic(\bbT)(\cX)$ is the space of homotopy classes of maps from $\cX$ to $\Pic(\bbT)$. By definition, an element $g \in \mathcal{R}(\cX)$ is a metric on $\cX$, and an element $\omega \in \Pic(\bbT)(\cX)$ is a cohomology class for $\cX$, valued in $\Pic(\bbT)$. We will think of such classes as SPTs, i.e. invertible TQFTs, a fact that we will justify in \S\ref{subsubection:functorialdiscrete}.

\begin{rem}\label{rem:WZW}
   If $\cX$ does not have a monoidal structure, then cohomology of $\cX$ with $\rU(1)$ coefficients captures WZW terms of a sigma model with target $\cX$. If $\cX$ has a monoidal structure, then it captures SPTs.
\end{rem}

\begin{example}
    Let $\bbT = \mathbf{2Vect}^{\mathrm{fd}}_\bC$ be the space of (1+1)d theories then the homotopy groups of $\Pic(\mathbf{2Vect}_\bC)$ are given by 
    \begin{equation}
        \pi_0( \Pic(\mathbf{2Vect}^{\mathrm{fd}}_\bC)) = 0, \quad \pi_1( \Pic(\mathbf{2Vect}^{\mathrm{fd}}_\bC)) = 0, \quad \pi_2( \Pic(\mathbf{2Vect}^{\mathrm{fd}}_\bC)) = \mathbb{C}^\times\,,  
    \end{equation}
    thus $\omega\in \Pic(\bbT)(\cX)$ can be taken to be a class in $\rH^2(\cX;\mathbb{C}^\times)$.
\end{example}

For clarity, we consider two instances of the target $\bbT$, given by $\bbT_M \times \bbR$ and $\bbT_L\times   \Pic(\bbT)$, which separates out the additional choices of metric and SPTs that go into gauging.

\begin{proposition}\label{prop:stackandgauge}
    Let $\cX$ be a space and consider two choices for the target: $\bbT_M \times \bbR$ and $\bbT_L\times   \Pic(\bbT)$.  
    \begin{enumerate}
        \item \label{item:1}  $n$-dimensional theories in  $\Fun(\cX,\bbT_M \times \bbR)$ which are fixed points of $\Aut(\cX)$ have symmetry generated by elements  $f\in \Aut(\cX)$ such that for  $g\in \bbR(\cX)$, $f^* g = g$.  
        \item \label{item:2} $n$-dimensional theories in  $\Fun(\cX,\bbT_L\times  \Pic(\bbT))$ which are fixed points of $\Aut(\cX)$ have symmetry generated by elements $f\in \Aut(\cX)$ such that for a degree $n$ cohomology class $\omega \in \Pic(\bbT)(\cX)$, $f^*\omega = \omega$. 
    \end{enumerate}
\end{proposition}
\begin{proof}
    The two cases are instantiations of the same idea, so it suffices just to prove the first. By the universal property of the product, an $n$-dimensional theory given by an element of $\Fun(\cX,\bbT_M\times \cR)$ is data of a pair of maps $(\cZ,g)$, where $\cZ \in\Fun(\cX,\bbT_M)$ and $g \in \Fun(\cX,\bbR)$. Thus a theory of $\Fun(\cX,\bbT_M \times \cR)$ is a fixed point of $\Aut(\cX)$ if the endomorphism preserves $(\cZ,g)$. Suppose that $\cZ$ is preserved by $\Aut(\cX)$. Since $g$ is pulled back along maps $f: \cX\to \cX$,  $g$ is preserved by those $f\in \Aut(\cX)$ for which $f^*g = g$.
\end{proof}

\subsubsection{Gauging with Defects}\label{subsub:defects}
We now introduce a second refinement of Proposal \ref{proposal:gauge} that incorporates  defects associated with the parameter space $\cX$. Gauging in the presence of these defects produces additional operators in the resulting gauge theory. Of particular importance are the 't Hooft operators, which provide the canonical example of such defect operators. When $\cX=\rB G$, genuine 't Hooft operators arise only after gauging. Nevertheless, they admit a natural precursor in the ungauged theory, namely a ``nongenuine'' codimension-3  defect inserted into the $d$-dimensional spacetime.\footnote{By nongenuine, we mean that it is attached to an operator of lower codimension.} In the path integral, the presence of such a defect requires integrating over field configurations that are singular along its support. Equivalently, the fields acquire nontrivial winding around a linking $S^2$, and these singular configurations are classified by the homotopy group $\pi_2(\cX)$. The gauging functor promotes these precursor defects to genuine operators of the gauge theory.


\begin{proposition}\label{prop:End}
Let $G$ be a compact connected Lie group and $\mathcal{X}=\mathrm{B}G$. Codimension-3 defects of
an $\mathcal{X}$-family, i.e.\ configurations that are singular along a codimension-3 locus
$\Sigma\subset M_d$, are labeled by
\[
\pi_2(\mathrm{B}G)\;\cong\;\pi_1(G).
\]
After gauging $G$, these defects become the 't~Hooft operators of the $G$-gauge theory, and the
magnetic $(d-3)$-form symmetry acting on them is the Pontryagin dual of the group $\pi_1(G)$.
\end{proposition}

\begin{proof}
Let $S^2\subset M_d\setminus\Sigma$ be a sphere linking $\Sigma$. A field configuration on
$M_d\setminus\Sigma$ restricts to a principal $G$-bundle on $S^2$, i.e.\ to a map
$S^2\to\mathrm{B}G$, and deforming the configuration away from $\Sigma$ does not change its
homotopy class. Since $G$ is connected, $\mathrm{B}G$ is simply connected, so free and based
homotopy classes agree: $[S^2,\mathrm{B}G]\cong\pi_2(\mathrm{B}G)$. The long exact sequence on homotopy of
$G\to\mathrm{E}G\to\mathrm{B}G$, with $\mathrm{E}G$ contractible, gives
$\pi_2(\mathrm{B}G)\cong\pi_1(G)$; equivalently, a $G$-bundle on $S^2$ is determined by the
homotopy class of its clutching function $S^1\to G$. Two defects fused along $\Sigma$ are linked
by a sphere that is the connected sum of their linking spheres, so labels add, and the labels form
the group $\pi_1(G)$. The defect refinement of \S\ref{subsection:mainresults} promotes these
precursors to genuine operators after gauging. Finally, the operators of the magnetic symmetry
measure the class of the bundle on a linking $S^2$, so they are labeled by characters of
$\pi_1(G)$.
\end{proof}

\begin{rem}
The defects of Proposition~\ref{prop:End} are not seen by $\mathrm{Aut}(\mathcal{X})$ alone.
By Lemma~\ref{lem:autBG}, $\mathrm{Aut}(\mathrm{B}G)\simeq\mathrm{Aut}_{\mathrm{Grp}}(G)/\!\!/G$,
and conjugation acts on each coset of $\mathrm{Inn}(G)\cong G/\mathrm{Z}(G)$ transitively with
stabilizer $\mathrm{Z}(G)$, so
\[
  \mathrm{Aut}(\mathrm{B}G)\simeq \mathrm{Out}(G)\times\mathrm{B}\mathrm{Z}(G),
  \qquad
  \pi_2\big(\mathrm{Aut}(\mathrm{B}G)\big)\cong\pi_1\big(\mathrm{Z}(G)\big).
\]
The induced map $\pi_1(\mathrm{Z}(G))\to\pi_1(G)$ is injective with image
$\ker\big(\pi_1(G)\to\pi_1(G/\mathrm{Z}(G))\big)$. It is an isomorphism when $G$ is a torus, but
not in general: for $G=\mathrm{SO}(3)$ it is $0\to\mathbb{Z}/2$, and for $G=\mathrm{U}(N)$ it is
$\mathbb{Z}\xrightarrow{\;N\;}\mathbb{Z}$. This is why the defect refinement is needed: the full
't~Hooft spectrum comes from $\pi_2(\mathcal{X})$, not from $\mathrm{Aut}(\mathcal{X})$.
\end{rem}

Motivated by this example, we can extend how the definition of the target category to account for theories equipped with defects associated with the parameter space $\cX$. More precisely, for each homotopy class in $\pi_n(\cX)$, we allow theories in the corresponding $\cX$-family to carry codimension-$n$ defect insertions. The gauging functor is then extended to act on these decorated theories, producing gauge theories together with the corresponding defect operators.

This situation differs fundamentally from that of  \S\ref{subsub:SPTs}. SPT phases are classified by representable functors, reflecting the fact that they are determined by maps into a universal classifying space. Defects, by contrast, arise from maps out of spheres, and are therefore naturally described by a corepresentable construction.
More  concretely,

\begin{proposition}\label{prop:withdefects}
    Let $q:S^{n-1} \to \cX$ be a codimension-$n$ defect with charge $q\in \pi_{n-1}(\cX)$.  Gauging $\cX$ in the presence of the defect gives an  $\cX$-gauge theory in the $q$ sector for the defect. 
\end{proposition}

\begin{example}
    Let $\cX = \rB G$, and consider defect insertions into the space of theories labeled by $q \in \pi_2(\rB G) = \pi_1(G)$.
 Gauging $G$ will produce a $G$-gauge theory in the charge $q$ 't Hooft monopole sector. \footnote{Technically, the magnetic charges live in the cocharacter lattice of $G$, and the group $ \pi_1(G)$ gives the topological magnetic charge of the $G$-bundle around the ’t Hooft monopole.}   
\end{example}

As we will see in examples, gauging $\cX$ in the presence of defects allows for non-invertible symmetries to arise in the gauged theory. As a culmination of the refinements of the gauging proposal we have the following omnibus result.
\begin{proposition}\label{prop:omni}
    Let $\cY$ be a space. Let $\bbT$ be a space of $n$-dimensional theories. 
    \begin{enumerate}
        \item Suppose that $\bbT_\cY \subset \bbT$ is a space of $n$-dimensional theories that contains the lattice of electric and magnetic charges associated to $\cY$.\footnote{By this we mean that $\bbT_\cY$ has the data of representations of $\cY$ which give rise to electric charges, and data of defect insertions as in Proposition \ref{prop:withdefects} which give rise to magnetic insertions.}
        \item Suppose that $\bbT_\cY$ has a decomposition $\bbT_\cY = \bbT_L \times  \Pic(\bbT)$.
    \end{enumerate}
    $n$-dimensional theories $\Fun(\cX,\bbT_\cY)$ which are fixed points of $\Aut(\cX)$ have symmetry generated by elements $f\in\Aut(\cX)$ which preserve a cohomology class $\omega \in  \Pic(\bbT)(\cX)$ under pullback, as well as the charge lattices.
\end{proposition}

\subsubsection{Constructing the $\sigma$-Model}

 Using the techniques from the previous subsection, we construct a $\sigma$-model with target $S^2$, whose symmetry is naturally predicted by the gauging proposal.
 We will also show that  anomalous $\sigma$-models which arise by adding a WZW term are, by Remark \ref{rem:WZW}, an incarnation of Proposition \ref{prop:stackandgauge}.

By Proposition \ref{prop:stackandgauge} Item \ref{item:1}, a theory in $\Fun(\cX,\bbT_M \times \mathcal{R})$ that is fixed under $\Aut(\cX)$, will have a 0-form global symmetry given by the subgroup of $\Aut(\cX)$ that preserves the metric $g \in \cR(\cX)$. In this section, the metric plays a role analogous to that of an SPT phase for a $(-1)$-form symmetry. Conceptually, we interpret it as additional  data on the parameter space $\cX$, encoding how the gauging is implemented.

For concreteness, let us take $\cX = S^2$ with the round metric. 
     The $S^2$ sigma model is described by a field $\varphi(x)$ viewed as a map $\Sigma \to S^2$. Locally we can take $\varphi ^a(x)$ to be a 2-component scalar, that parametrizes $S^2$. The action is

\begin{equation}\label{eq:sigmamodel}
    S = \frac{1}{2\lambda} \int d^2x\, g_{ab}\partial_\mu \varphi^a \,\partial^\mu \varphi^b,
\end{equation}
with $g_{ab}$ a chosen $S^2$ metric in the local coordinates, and $\lambda$ given by the inverse radius squared of $S^2$. If $g$ is the round metric, the symmetry we expect from Corollary \ref{cor:newsym} is classified by the space $\rB \mathrm{Isom}(S^2)^+$, the classifying space of metric and orientation preserving symmetries of  $S^2$, and is equivalent to  $\rB \SO(3)$.    However, if one were to flatten the sphere by deforming the metric, then this maximal amount of symmetry would not be preserved. This is reflected in Proposition \ref{prop:stackandgauge}  Part \ref{item:1}, i.e. the elements of $\SO(3)$ would not preserve a metric that is not round under pullback.  

Using the perspective in \S\ref{subsub:defects}, which studies the target theories that include defect insertions, we can identify the 't Hooft operators contained in the theory upon gauging $S^2$ as follows.  Before gauging $S^2$ for the $\sigma$-model, consider first inserting defects of dimension $(d-3)$ into the trivial theory in $\bbT_M\times \cR$, defined on a spacetime manifold $\Sigma_d$.
The defects introduce singular  $\varphi(x)$ configurations. When gauging, one could perform the path integral over the configurations such that $\int _{\Sigma_2}\varphi^*(\Omega)=n$, where $\Sigma_2\cong S^2$ is a 2-sphere in  $\Sigma_d$ that links with the $(d-3)$-dimensional support of the defect, and $\Omega$ the volume form of the target $\cX = S^2$. Post gauging, the defects are interpreted as 't Hooft operators. The singular constraint then has the interpretation as projecting the theory to the sector where the 't Hooft operators have charge $n$.  In light of this fact, we can thus inspect properties of $\cX$ to extract the 't Hooft operators of the gauge theory. As mentioned in Proposition $\ref{prop:withdefects}$, the singular configurations $\varphi(x)$ with respect to the $S^2$ that links with the defect are parametrized by the group $\pi_2(\cX) = \Z$ \cite{Aharony:2013hda,Kapustin:2005py}. This technique of gauging in the presence of a defect will be used again to greater effect in \S\ref{subsection:axionmaxwell}, to exhibit non-invertible symmetries.

\subsubsection{Incorporating WZW Terms}

We now consider gauging on the trivial theory, twisted by an SPT given by an odd element in  $\rH^{1}(S^2;\rU(1)) = \rH^2(S^2;\Z)$, producing a ``twisted'' $\sigma$-model, where the spacetime $\Sigma$ is 2-dimensional. 

\begin{lemma}
    The transgression map $\tau : \rH^2(S^2; \Z) \to \rH^3(\rB \SO(3); \Z )$ is given by mod 2 reduction. 
\end{lemma}
\begin{proof}
    The Borel fibration
\begin{equation}
    S^2 \to E\SO(3) \times_{\SO(3)} S^2 \to \rB \SO(3)\,,
\end{equation}
induces a Serre spectral sequence that converges to the cohomology of $E\SO(3) \times_{\SO(3)} S^2 \cong \rB \SO(2)$. In particular, the integral cohomology is given by the ring $\rH^*(\rB \SO(2); \Z) = \Z[u]$, where $u$ is in degree 2. This implies that there must be a transgression $\tau :\rH^2(S^2; \Z) \to \rH^3(\rB \SO(3); \Z)$ on the $E_3$-page. The generator of $\rH^3(\rB \SO(3); \Z)$ is order 2, coming from an integral lift of $w_3$. Thus the kernel of $d_3$ is the subgroup $2 \Z \hookrightarrow \Z$ and therefore the odd elements of $\rH^2(S^2;\Z)$ transgress to $\rH^3(\rB\SO(3);\Z)$.
\end{proof}
 Pick an odd multiple $k$ of the generator  $c \in \rH^2(S^2; \Z)$, called the WZW term. Thanks to the transgression, using the WZW term we can construct an anomalous $\sigma$-model with anomaly $k$. 
Let $\Sigma_3$ be a 3-manifold such that $\partial \Sigma_3 = \Sigma_2$, and  let $\widetilde{\varphi}: \Sigma_3 \to S^2$ with the condition that $\widetilde{\varphi}|_{\partial \Sigma_3} = \varphi$. 
As before, we gauge $S^2$ with the round metric on the trivial 2d theory in the presence of a WZW term. This resulting theory has action
\begin{equation}\label{eq:sigmamodelWZW}
    S = S_0 + k\int_{\Sigma_2}{\varphi}^* (c)\,,
\end{equation}
where $S_0$ takes the form of the action in Equation \eqref{eq:sigmamodel}. Suppose that 
 $\omega \in \rH^3(\rB \SO(3);\Z)$ is in the image of the transgression, which in terms of a differential is given by $\delta  (k\cdot c) = \omega $. In this case, the action in Equation \eqref{eq:sigmamodelWZW} has an anomaly for the $\SO(3)$ symmetry given by
 \begin{equation}
      \int_{\Sigma_3} A^*(\omega )\,,
 \end{equation}
 where $A:\Sigma_3\to \rB \SO(3)$.
\subsection{2-Group and Higher Groupoid Symmetry}\label{subsection:2group}

In order to showcase Corollary \ref{cor:highergroup}, we construct a gauge theory which has a 2-group global symmetry $\cG$  that fits into the sequence 
\begin{equation}\label{eq:2groupeq}
    1 \rightarrow \rB^2 \Lambda \rightarrow \rB \mathcal{G} \rightarrow \rB G \rightarrow 1\,,
\end{equation}
specified by a Postnikov class $\omega \in \rH^3(\rB G; \Lambda)$ \cite{Benini:2018reh,Cordova:2018cvg,Yu:2020twi}, where $G$ and $\Lambda$ are finite group.\footnote{2-group symmetries involving continuous groups have been studied in \cite{Arbalestrier:2025poq}.} To obtain such a theory, the logic will be to realize the $0$-form symmetry $G$ from the gauging of a $(-1)$-form symmetry, and the 1-form symmetry $\Lambda$ as the center symmetry from the gauging of a $0$-form symmetry. Therefore the starting point is a family of trivial theories parametrized by $G$, each one with a $\Lambda$ global symmetry. To reproduce the 2-group by gauging, the $(-1)$- and $0$-form symmetries must be intertwined. This is described by a sequence 
\begin{equation}\label{eq:-1 form sequence}
    1 \rightarrow \rB \Lambda \rightarrow  \mathcal{H} \rightarrow  G \rightarrow 1\,,
\end{equation}
where $\cH$ is an extension between a $(-1)$-form $G$-symmetry and a 0-form $\Lambda$-symmetry specified by a class $\eta \in \rH^2(G; \Lambda)$. Given the 
fiber sequence 
\begin{equation}\label{eq:fiberseq}
    G \to \pt \to \rB G\,,
\end{equation}
there is a transgression map $\tau: \rH^2(G; \Lambda) \to \rH^3(\rB G; \Lambda)$ which can be seen from the Serre spectral sequence induced by \Cref{eq:fiberseq}. In this case, $\tau$ is an isomorphism. 

For our example we take the space $\cH$ to be constructed from the $(-1)$-form symmetry $G = \SO(3)$,  0-form symmetry $\Lambda = \Z/2$, and a class $\eta \in \rH^2(G;\Lambda)$. Let us denote by $\Phi: \Sigma_d\to \SO(3)$ the background field for the $(-1)$-form symmetry and by $A$  the 1-form background field for the $\Z/2$-symmetry. Requiring \eqref{eq:-1 form sequence} is equivalent to imposing that $A$ is not closed, but 
\begin{equation}\label{eq:constraint}
    \delta A = \Phi^* (\eta)\,.
\end{equation}

We now want to construct our theory with 2-group symmetry by gauging $\mathcal{H}$. To do that we first gauge the $\Z/2$-symmetry by promoting $A$ to a dynamical field $a$. After this first step we have an $\SO(3)$-parametrized families of $\Z/2$ gauge theories. The $\Z/2$ gauge theories can be presented using the action
\begin{equation}
\frac{2\pi i}{2}\int b \cup \delta a    
\end{equation}
where $b$ is a $(d-2)$-form $\Z/2$ gauge field. The non-triviality of this family comes from the fact that, once the background $\Phi$ is turned on, the dynamical field $a$ fails to be closed. To obtain this, the coupling with the background is
\begin{equation}
    \frac{2\pi i}{2}\int b \cup \delta a -\frac{2\pi i}{2}\int b\cup \Phi ^*(\eta) \ .
\end{equation}
Next we gauge the $(-1)$-form symmetry $\SO(3)$ by promoting $\Phi$ to a dynamical scalar $\varphi$, hence obtaining a non-linear $\sigma$-model as in \S\ref{subsection:sigma}:
\begin{equation}\label{eq:2grouptheory}
    S = \frac{1}{2 \lambda} \int \Tr(\varphi^{-1} \partial \varphi\, \varphi^{-1} \partial \varphi ) +    \frac{2\pi i}{2}\int b \cup \delta a -\frac{2\pi i}{2}\int b\cup \varphi ^*(\eta) \,.
\end{equation}

Notice that the equation of motion of the $(d-2)$-form dynamical field $b$  sets $\delta a = \varphi^*(\eta)$. Due to Corollary \ref{cor:newsym} we obtain a $\Z/2$ 1-form symmetry obtained from gauging the $\Z/2$ 0-form symmetry. This  $\Z/2$ 1-form symmetry acts on the line operators $\exp(i \int_\gamma a)$, and we introduce a background 2-form field $\cB$, by adding a term $i\pi \int b\cup \cB$.
We also obtain a 0-form $\SO(3)$-symmetry which acts on $\varphi$ from gauging the $(-1)$-form $\SO(3)$-symmetry. We denote its respective background field by $\cA: \Sigma_d \to \rB \SO(3)$.

Thanks to the transgression map, we denote by $\tau(\eta)=\omega \in \rH^3(\rB G;\Lambda)$ the Postnikov class that defines the 2-group denoted $\mathcal{G}$ in Equation \eqref{eq:2groupeq}. In order to show that the theory in Equation \eqref{eq:2grouptheory}  exhibits a 2-group symmetry, we  need to show that in the action the field $\cB$ transforming as 
\begin{equation}
    \delta \cB = \cA^*(\omega)\,,
\end{equation}
will preserve the action.
A consequence of the transgression map is the relationship 
\begin{equation}
    \delta \varphi^*(\eta)=\cA^*(\omega)\,.
\end{equation}
Consider a gauge transformation  $b\mapsto b + \delta\xi$ applied to the action. While the first term is invariant, the remaining three transform as 
\begin{equation}
i\pi \int (b+\delta \xi) \cup \delta a -i\pi\int (b+\delta \xi) \cup \varphi^*(\eta) +  i\pi \int (b+\delta \xi) \cup \cB\,.
\end{equation}
The first term above is invariant upon integration by parts. We see the last two terms are invariant only if 
\begin{equation}
   \delta \cB= \delta \varphi^*(\eta)=\cA^*(\omega) \,,
\end{equation}
which is precisely the 2-group relation we desire.

\subsection{(2+1)d Abelian TQFTs}\label{subsection:CS}

We explain how to realize 
 $\rU(1)$ Chern-Simons theory at level $k\in \rH^4(\rB \rU(1); \mathbb{Z})$ and contrast it with $\rU(1)$ BF-theory \cite{Brennan:2024fgj,Antinucci:2024zjp}. Both are TQFTs that have a 1-form $\Z/k$-symmetry, but are fundamentally different as gauge theories. In fact, Chern-Simons is not canonically realized from Proposal~\ref{proposal:gauge} without additional data. The key lessons emerging from this example are that the construction of a gauge theory depends fundamentally not only on the geometry of the source space $\cX$, but also on the categorical properties of the target, as well as the question of whether or not we are considering an absolute or relative theory. For further discussions see Appendix \ref{appendix:Chernsimons}.

 Recall from Theorem \ref{thm:lurietheorem} that (2+1)d oriented TQFTs are classified by objects of
\[
\bbT = (\mathbf{3Vect}_\bC^{\fd})^{\SO(3)}.
\]
By using the category $\mathbf{3Vect}_\bC^{\fd}$, we specifically mean that the (bosonic) TQFT is built from fusion categories.  The choice of level $k \in \rH^3(\rB \rU(1); \mathbb{C}^\times)$\footnote{We will always mean with continuous $\mathbb{C}^\times$ coefficients, rather than discrete coefficients.} gives rise to a (2+1)d SPT which we can stack onto the trivial (2+1)d theory, defined as the monoidal unit $\mathbf 1 \in \bbT$, and subsequently gauge $\cX = \rB \rU(1)$. In the framework of Proposal \ref{proposal:gauge}, the trivial theory $\mathbf 1$ is a fixed point of $\rU(1)\subset \Aut(\cX)$, but upon stacking the trivial theory by the SPT labeled $k$, Proposition \ref{prop:stackandgauge} Item \ref{item:2} shows that only the subgroup $\Z/k \subset \rU(1)$ is the symmetry at the fixed point. Combined with Corollary \ref{cor:fixedpoint}, the theory we obtain after stacking by $k$ and gauging a $\rU(1)$ 0-form symmetry on the trivial theory has a 1-form $\Z/k$-symmetry. The theory we construct in this way is (2+1)d BF theory, but how do we know it is not Chern-Simons theory? One particularly important feature of Chern-Simons is that the quantum theory depends on framing data of the background manifold. In contrast, (2+1)d BF-theory naively shares many properties with Chern-Simons theory when it comes to the global symmetries, but crucially does \textit{not} depend on a background framing. We will explain how this difference is  captured by the target category, and not by the input parameter space.\footnote{Categorically, BF-theory is Witt trivial i.e. realized as a Drinfeld center while Chern-Simons theory is Witt nontrivial, however we will be more explicit and not invoke this language.} 

 Recall that the Chern-Simons theory is defined using the data of a class in  $\rH^4(\rB^2 \Z/k; \mathbb{C}^\times)$, the group of quadratic forms on $\Z/k$.  Let the background field for the $\Z/k$-symmetry be a 2-form $B$, then the anomaly for the 1-form symmetry has an action given by
 \begin{equation}\label{eq:anomalyCS}
     S = \frac{2\pi i}{2k} \int \mathfrak P(B)\,,
 \end{equation}
  where $\mathfrak P$ is the Pontryagin square. In contrast, a (2+1)d BF-theory can also enjoy a 1-form $\Z/k$-symmetry, but this symmetry is anomaly free. Instead, there is a mixed anomaly \begin{equation}\label{eq:anomalyBF}
     S = \frac{2\pi i}{k} \int B \cup C
 \end{equation}
 where $C$ is a background field for a second, dual $\Z/k^\vee$-symmetry, whose topological operators link with the topological operators for the $\Z/k$ 1-form symmetry. Moreover, the necessary framing data for Chern-Simons theory is reflected in the fact that the theory requires a quadratic refinement of the bilinear form. This refinement is intimately related to the central charge i.e. framing anomaly and is needed to define the twists $\theta_a$ of anyons $a$, which specify their self statistics \cite{Witten:1988hf}; the central charge is subsequently defined via the formula \begin{equation}
    e^{2\pi i c/8} = \frac{1}{\mathcal{D}}\sum_a d^2_a\theta_a\,,
\end{equation}
where $\mathcal{D}$ is known as the total quantum dimension.  The quadratic refinement is also used to write down the anomaly in  \eqref{eq:anomalyCS}. In terms of tangential structures, one could interpret the framing as providing the extra data needed to lift the bilinear form, which only depends on an orientation, to a quadratic refinement. Changing the framing changes the Chern–Simons partition function on an oriented manifold. In this sense, the failure to define Chern-Simons  canonically on oriented manifolds is precisely the framing anomaly.  On the other hand, (2+1)d BF-theories are defined just from a bilinear form rather than a quadratic form. This implies that BF-theory only depends on an orientation rather than a framing, and the central charge of this theory is trivial. Both the central charge and the $\Z/k$-anomaly can be seen from the full group which classifies anomalies for (2+1)d oriented theories with 1-form $\Z/k$-symmetry. Since the quantization procedure depends on a choice of linearization, the target category $\bbT$ must supply this information. We will discuss this in detail in Appendix \ref{appendix:Chernsimons}, where we explain why anomalies are not picked up by Proposal \ref{proposal:gauge}.  The crucial difference between oriented theories and framed theories also manifests on the lattice. To realize Chern-Simons as a bosonic, and hence oriented theory, from a local Hamiltonian on a finite dimensional Hilbert space, we would need to recover the data of the framing. But as argued in Appendix \ref{appendix:Chernsimons}, this should not be possible working purely in (2+1)d.\footnote{We also understand that using infinite dimensional Hilbert spaces is a possibility for realizing Chern-Simons, and does not require a bulk. However, we believe that this would leave the realm of fusion categories in the same way as extending Chern-Simons to a point also does, see Appendix \ref{appendix:Chernsimons} for more detail on the latter point.}

\begin{rem}
 The theories obtained by gauging \(\cX\) in Proposal \ref{proposal:gauge} should, in general, be regarded only as ``fully extended theories'', analogous to fully extended TQFTs. Indeed, the gauging procedure alone does not determine the additional data required to decide whether the resulting theory is absolute or instead arises as the boundary of a higher-dimensional invertible theory. We believe that the gauging perspective we adopt is closely related to lattice constructions of gauge theories without chiral fermions: in both cases, one is attempting to build a fully extended gauge theory, which helps explain the well-known difficulty of realizing Chern-Simons theory purely in (2+1)-dimensions by standard lattice methods.
\end{rem}

\begin{rem}
The limitations of Proposal \ref{proposal:gauge} become even more apparent when one attempts to recover nonabelian Chern--Simons theories. A natural approach would be to take \(\cX=\rB G\) and modify the trivial theory with an SPT phase determined by a class $k \in \rH^4(\rB G;\Z)$.
One could then try to apply the same gauging procedure as in the abelian case. However, this construction fails to reproduce the expected dependence on the Chern--Simons level. Indeed, the resulting 1-form symmetry is given by the center $\rZ(G)$, which depends only on the gauge group and is entirely independent of the level \(k\). By contrast, the \(1\)-form symmetry of nonabelian Chern--Simons theory generally depends on both the gauge group and the level. This discrepancy indicates that the data of the parameter space \(\cX\) together with the target category is insufficient to recover nonabelian Chern--Simons theory, further illustrating that essential information to define a relative theory lies beyond the scope of Proposal \ref{proposal:gauge} itself. In this sense it is good to separate Chern-Simons theory from these fully extended gauge theories given that its mathematical structure is different.
\end{rem}

\subsection{Axion-Maxwell Theory}\label{subsection:axionmaxwell}

In this section, we construct the (3+1)d Axion–Maxwell theory using the approach developed in the preceding sections and analyze its global symmetry structure. We then show how the non-invertible symmetries of the theory can be understood within the framework of Proposal \ref{proposal:gauge}. We first give a quick review of the theory and its symmetries. We then give a refinement of the gauging proposal in which the target for the space of theories includes defects for the space $\cX$. This is necessary for recovering non-invertible symmetries, and will also be used in \S\ref{subsection:electrodynamics}.

\subsubsection{Symmetries of Axion-Maxwell Theory}\label{subsub:reviewsym}
The action for Axion-Maxwell theory is given by 
\begin{equation}
    S = \int_\cM d^4x \,\left(\frac{1}{2e^2} f\wedge \star f + \frac{ik}{8\pi^2} \theta f\wedge f + \frac{R^2}{4 \pi} d\theta \wedge \star d \theta\right)\,.
\end{equation}
What is called the ``axion-photon'' coupling, denoted by  $k$ in the Lagrangian, takes values in $\Z$  when the theory lives on a spin four-manifold $\cM$.
\begin{lemma}\label{lem:symmetriesAM}
    The Axion-Maxwell theory has a $\Z/k$ 0-form symmetry, and $\Z/k$ 1-form symmetry.
\end{lemma}

\begin{proof}
We observe that under the shift $\theta \mapsto \theta + \alpha$, the action shifts by
\begin{equation}
    \delta S = \frac{i k \alpha}{8 \pi^2} \int d^4 x \,f \wedge f\,.
\end{equation}
The quantity $\frac{1}{8 \pi^2} \int d^4 x\, f \wedge f = N$ where $N$ is an integer and therefore the shift in the action is a symmetry of the path integral if $\alpha = \frac{2 \pi \ell }{k}$ for $\ell \in \Z$. This is the $\Z/k$ 0-form symmetry. To see the anomaly for the symmetry note that the corresponding  current for the shift symmetry is $J =  \frac{R^2}{2 \pi} d \theta$, since $d \star \!J = \frac{i k }{8 \pi^2 }f \wedge f$. As a consequence the operator $\cU^\alpha=\exp(i\alpha \int_{\Sigma_3} \star J)$ for $\alpha \mod 2\pi$ is not topological. In particular, under a variation of $\Sigma_3$ we pick up a term given by 
\begin{equation}\label{eq:anomalyterm}
    \frac{ik \alpha}{8 \pi^2 }f \wedge f = \frac{2 \pi i k}{2} \frac{\alpha}{2\pi} \frac{f \wedge f}{4 \pi^2}.
\end{equation}

To exhibit the $\Z/k$ 1-form symmetry we consider the following integration by parts
\begin{equation}
    \frac{i k}{8 \pi^2} \int d^4x \,\theta f\wedge f =   \frac{i k}{8 \pi^2} \int d^4x \, A \wedge d \theta \wedge f\,.
\end{equation}
Let $A \mapsto A + \lambda$ where $d\lambda =0$, and on a 1-cycle of the manifold we have $\int_\gamma \lambda = \alpha$. Under the shift in $A$, the action changes by the term
\begin{equation}
    \delta S = \frac{i k \alpha}{8 \pi^2}\int d^3 x\,  d \theta \wedge f\,.
\end{equation}
We see that the path integral is invariant under the shift in $A$ if and only if $\alpha = \frac{2 \pi \ell}{k}$ and $\ell \in \Z$. 
\end{proof}

Using this fact, in the following construction we will establish that  Axion-Maxwell theory has topological operators labeled by $\frac \alpha {2\pi} \in \mathbb Q/\Z$.
\begin{rem}
    If however $\alpha = \frac{2\pi \ell}{k}$ as in the previous Lemma \ref{lem:symmetriesAM}, then $\cU^\alpha$ would be a topological operator since $\frac{1}{8 \pi^2}\int f\wedge f$ is an integer on a spin manifold. We will therefore suppose $\alpha$ does not satisfy this in the following construction.
\end{rem}

\begin{construction}\label{construction:topological}
We now present a construction of non-invertible symmetries in Axion-Maxwell theory following \cite{Choi:2022jqy,Cordova:2022ieu,Choi:2022fgx}.
A natural way to make $\cU^\alpha$ topological is to consider a four-manifold $D_4$ such that  $\partial D_4 =\Sigma_3$, with a theory on $D_4$ that cancels the anomaly of $\cU^\alpha$ placed on $\Sigma_3$. However, this would not be an honest 3-dimensional operator. Instead, we consider a  cylindrical configuration for $D_4$ such that $\partial D_4 = \Sigma_3 \sqcup \Sigma'_3$, where on $\Sigma'_3$ we place a topological theory with the same anomaly as $\cU^\alpha$ placed on $\Sigma_3$. Compactifying $D_4$ would then result in a topological, purely 3-dimensional operator. A natural choice of topological theory would be a minimal abelian TQFT $\cA^{q,p}$ \cite{Moore:1988qv,Hsin:2018vcg}, which has $\Z/q$ 1-form symmetry, and $\gcd(q,p)=1$. Let $B$ be a background field for this symmetry, then $\cA^{q,p}$ has an anomaly for the $\Z/q$ 1-form symmetry given by 
 \begin{equation}\label{eq:anomalyforA}
     \exp\left(\frac{2\pi i p}{2q}\int B \cup B\right)\,.
 \end{equation}
 In Equation \eqref{eq:anomalyterm}, let us define $ \frac{k \alpha}{2 \pi} = \frac{p}{q}$, so that 
 \begin{equation}
     \alpha = \frac{2\pi p}{k q} \in \mathbb{Q}/\Z\,.
 \end{equation}
 Furthermore, let $B= \frac{f}{2\pi}$ in Equation \eqref{eq:anomalyforA}. Then the composite 3-dimensional operator 
\begin{equation}
    \widetilde{\cU}^\alpha = \cU^\alpha \boxtimes \cA^{q,p}, \quad \alpha \in \mathbb Q/ \Z\,,
\end{equation}
is topological, as the anomalies cancel. Therefore we can contract the common bulk $D_4$.
 
\end{construction}

\subsubsection{Recovering The Symmetries of Axion-Maxwell Theory from  Proposal \ref{proposal:gauge}}\label{subsubsection:noninvaxionmaxwell}

We now consider Axion-Maxwell theory from the perspective of our gauging proposal, showing that it is possible to exhibit its invertible and non-invertible symmetries in a systematic way.
The input is a family of (3+1)d trivial theories parametrized by
$$\cX=S^1\times\rB\rU(1)\,,$$
with an SPT labeled by the integer $k$.
By the K\"unneth formula,
$\rH^5(S^1\times\rB\rU(1);\Z)\cong\Z$ with a choice of generator
$c\otimes c_1^2$, where $c$ and $c_1$ generate $\rH^1(S^1;\Z)$ and
$\rH^2(\rB\rU(1);\Z)$ respectively. We use the spin normalization of the topological term displayed below.
The $\cX$ parametrization allows a background
$f:\cM_4\to\cX$, with components\footnote{As in the preceding examples, $\theta$ and $A$ denote both the classifying maps and their field representatives.}
\begin{equation}
 \theta:\cM_4\longrightarrow S^1,
 \qquad A:\cM_4\longrightarrow\rB\rU(1).
\end{equation}
Suppose these data admit an extension to a higher dimension  $(\cM_5,\widetilde\theta,\widetilde A)$, where
$\partial\cM_5=\cM_4$, and let
$$\overline c=\widetilde\theta^*c\in\rH^1(\cM_5;\Z),  \quad 
\overline c_1=\widetilde A^*c_1\in\rH^2(\cM_5;\Z)\,.$$ The SPT partition function, with the convention $Z=e^{-S}$, is
\begin{equation}\label{eq:SPT axionmaxwell}
 Z[\cM_4;\theta,A]
 =\exp\left(-\pi ik\int_{\cM_5}
              \overline c\cup\overline c_1^2\right).
\end{equation}
The notation includes connection and boundary data, with local representatives given by
$$\overline c=d\widetilde\theta/(2\pi)\,, \quad  \overline c_1=d\widetilde A/(2\pi).$$ Locally this is the topological action
$ik\int_{\cM_4}\theta f\wedge f/(8\pi^2)$, where the coefficient is half the ordinary $2\pi i$ normalization; the spin structure on $\cM_4$ allows every integer $k$.\footnote{On a closed spin five-manifold the pairing of $c\cup c_1^2$ is even, so the phase is independent of an allowed extension. Without a spin structure on $\cM_4$, one requires even $k$.}

Turning $\theta$ and $A$ into dynamical fields, i.e.\ gauging $\cX$, produces Axion-Maxwell theory with the kinetic terms specified above. For $k=0$, the shift and electric center components are
$\rB\rU(1)\times\rB^2\rU(1)$. For $k\ne0$, the corresponding components are
$\rB\Gamma_1\times\rB^2\Gamma_2$, where $\Gamma_1\subset\rU(1)$ and
$\rB\Gamma_2\subset\rB\rU(1)$ preserve the full SPT functional. Both $\Gamma_1$ and $\Gamma_2$ are isomorphic to $\Z/k$, which recovers the symmetries of this theory in Lemma \ref{lem:symmetriesAM}. 

To detect non-invertible symmetries we consider gauging with defect insertions as in \S\ref{subsub:defects}. One type of defect that can be added into  
the family of theories before promoting $\theta$ and $A$ to dynamical fields is a lower-dimensional SPT. Choose a submanifold $\Sigma_p\subset\cM_4$ and a $p$-dimensional SPT defined by the class
$\eta\in\rH^{p+1}(S^1\times\rB\rU(1);\Z)$. When the fields extend to
$\Sigma_{p+1}\subset\cM_5$, with $\partial\Sigma_{p+1}=\Sigma_p$, the modified partition function is
\begin{equation}
 Z^{(\Sigma_p,\eta)}[\cM_4;\theta,A]
 =Z[\cM_4;\theta,A]\,
   \exp\left(2\pi i\int_{\cM_5}
       \widetilde f^*\eta\wedge\delta_{\cM_5}(\Sigma_{p+1})\right).
\end{equation}
Here $\widetilde f:\cM_5 \to \cX$ denotes the chosen extension, and
$\delta_{\cM_5}(\Sigma_{p+1})$ has degree $4-p$, so the integrand has degree five. As in \eqref{eq:SPT axionmaxwell}, the expression includes the connection and boundary data of the SPT. 
As an example of such a defect, consider $p=1$ and $\eta = q c_1$. This manifests as a Wilson line $W_q(\Sigma_1)$, with support $\Sigma_1$.

Another type of defect insertion has a \emph{disorder-like} definition: one first removes the support of the defect defined on $\Sigma_p$ from space-time. One then modifies the path integral domain to include configurations $\theta$ and $A$ which are singular on $\Sigma_p$, and have a prescribed magnetic or winding data around it. Formally this goes as follows. Consider the inclusion map  $\iota:\cM_4\setminus\Sigma_p\to\cM_4$, choose a characteristic class
$\nu\in\rH^{3-p}(S^1 \times \rB \rU(1);\Z)$ representing the particular magnetic and winding data one wants to constrain, and a class
$\mu\in\rH^{3-p}(\cM_4\setminus\Sigma_p;\Z)$ identifying the values we want to assign to them. Then the prescribed singularity on $\Sigma_p$ means that the allowed maps
$f:\cM_4\setminus\Sigma_p\to\cX$ must satisfy
\begin{equation}
 f^*\nu=\mu
 \quad\bmod\ \iota^*\rH^{3-p}(\cM_4;\Z)\,.
\end{equation}

This defines an 't Hooft-type defect $T_{\nu,[\mu]}(\Sigma_p)$, with
$\mu_1\sim\mu_2$ when they differ by a class extending over $\cM_4$.
An example of such a defect is a monopole line $T_{c_1,m}(\Sigma_1)$, where
$m=\int_{S^2}\overline c_1\in\Z$ and $S^2$ links with $\Sigma_1$.
Another example is a vortex string $V_{c,w}(\Sigma_2)$, where
$w=\int_{S^1}\overline c\in\Z$ and $S^1$ links with $\Sigma_2$.
The charges describe the indicated boundary conditions; any additional data needed to define the defects are retained. We denote the set of all possible defects (in all allowable codimension) by $\cD$, and we notice that this carries a natural algebra structure $\cD \times \cD\rightarrow \cD$ given by the sum of charges appearing in the OPE of the defects.

For categorical $0$-form symmetries of bosonic theories in $n>2$ dimensions, in the absence of non-trivial genuine topological operators of codimension-$k$ where $k>1$, the normalized action of simple symmetry defects on genuine local operators is invertible. This statement was proven explicitly in $3$-dimensions in \cite{Johnson-Freyd:2020ivj}, and studied in \cite{Putrov:2026csz}. 
Therefore, to see non-invertibility of the 0-form symmetries one needs to observe their action on extended defects. On the other hand, this provides a helpful principle: non-invertible 0-form symmetries in $d>2$ arise from invertible symmetries broken by the presence of defects.
 This motivates looking for categorical symmetry generators through the refined gauging procedure: 
 \begin{enumerate}
     \item Pick a restriction of the algebra of all extended defects that exists in the theory.
     \item Determine the ordinary symmetries of the restricted theory.
     \item Recover topological operators of the full theory which can act in a non-invertible way on the excluded defects, i.e. have a kernel on the excluded defects.
 \end{enumerate}

Restricting to a subalgebra $\cW\subset\cD$ means allowing only a specific subset of insertions whose charges are closed under OPE. Let $\cT_{\cW}\in \bbT$ denote the corresponding restricted gauged theory ($\cT_{\cD}$ is the full theory).  For $\cW=1$, i.e. the trivial extended defect, we retain the strictly local sector without extended insertions. 
\begin{rem}
    We restrict to subalgebras $\cW\subset\cD$ compatible with finite gauging. This means that the charges retained by $\cW$ form a subgroup of finite index in the full charge group carried by $\cD$: the quotient by the retained subgroup must be finite.  
The neutral charge sector is therefore allowed when the full charge group is finite, but not when it is $\Z$ or $\Z^2$. 
\end{rem}

Once $\cW$ is specified, we can use our gauging procedure with defects to compute $\cS_{\cW}$, namely the invertible symmetries of $T_{\cW}$. In general, this symmetry is allowed to permute the defects in $\cW$. Consider two subalgebra $\cW_2 \subset \cW_1 \subset \cD$. In the special case in which the preserved symmetry leaves all defects invariant (rather than permuting them), we have the nesting property
\begin{equation}\label{eq:restricted-symmetry-inclusion}
 \cS_{\cW_1}\subseteq\cS_{\cW_2}
 .
\end{equation}
In this case the full categorical symmetry can be obtained with a colimit procedure. We first consider a sequence of subalgebras $\left\{ \cW_n \right\}_{n\in\Z_{>0}}$ with the property that 
\begin{equation}
    \cW_{n+1} \subset \cW_n \ , \ \ \ \ \ \varprojlim_n \cW_n =1 \,.
\end{equation}
By $\varprojlim_n \cW_n =1$, we mean that the subalgebra which intersects with all sectors $\cW_n$ comprises only of the trivial defect. The limit is ordered by divisibility.
The full symmetry is then
\begin{equation}
   \cS= \varinjlim_n\cS_{\cW_n}
\end{equation}

However, the symmetry need not come from a colimit when defects are permuted. Instead, we retain the symmetry operators obtained by the modified gauging from every admissible $\cS_{\cW}$, and close their union under products. The family of symmetries $\cS_\cW$ are then preserved in subsectors of the full theory, but broken by extended defects. This produces a categorical symmetry labeled by
 \begin{equation}\label{eq:restricted-symmetry-union}
   \cS=\left\langle\bigcup_{\cW}\cS_{\cW}\right\rangle ,
\end{equation}
where the brackets denote closure under composition. The corresponding topological operators need not obey a grouplike composition law. In particular, an element of $\cS_{\cW_1}$ is retained even if it is not a symmetry of a further restriction to $\cT_{\cW_2}$. Notice that when \eqref{eq:restricted-symmetry-inclusion} holds and the restrictions form a directed family, the union is already closed under composition, and the same result is obtained as the colimit.
\begin{rem}
One point needs to be clarified. A non-trivial topology of spacetime can also be understood as the presence of defects in a topologically trivial spacetime $\bR^4$.\footnote{This fact was stressed in \cite{Debray:2025iqs} and studied in more generality therein from the perspective of \textit{characteristic structures}.}
To be precise, the restriction on defects should then be formulated starting from $\bR^4$, and aside from physical insertions, we allow \emph{auxiliary defects} that control how a theory is presented on a topologically non-trivial manifold. Such defects retain the gluing, metric, spin, and bundle data that would otherwise be specified as part of the spacetime and its backgrounds. Thus the auxiliary insertions are not additional physical excitations, and flat space is a reference presentation, not a replacement of the original metric by a flat metric.
For example, the fluxes through the two sphere factors of $S^2\times S^2$ are encoded by two auxiliary magnetic charges, even without physical monopole lines. Both must obey an imposed magnetic restriction. This is the sense in which they play the role of monopole insertions in the flat-space description.  
\end{rem}

Let us apply the gauging principle with defect insertions to Axion-Maxwell theory with $k\ne0$. Take $\cW_n\subset\cD$, with $n\in\Z_{>0}$, to impose $m\in n\Z$ on monopole lines $T_{c_1,m}$. This magnetic restriction has finite index $[\Z:n\Z]=n$; keeping only zero magnetic charge would have infinite index and is not included. When using the five-dimensional presentation, we choose an extension for these restricted data and a class
$\overline c_1'\in\rH^2(\cM_5;\Z)$ with $\overline c_1=n\overline c_1'$ in \eqref{eq:SPT axionmaxwell}.
The SPT phase becomes
\begin{equation}
 \exp\left(-\pi ikn^2\int_{\cM_5}
               \overline c\cup(\overline c_1')^2\right).
\end{equation}
Thus the closed-manifold SPT phase is invariant under shifts by $\alpha=2\pi\ell/(kn^2)$, hence the restricted $0$-form symmetry is labeled by $\Z/(kn^2)$. Thus we find a categorical symmetry labeled by $\bigcup_{n\in\Z_{>0}}\Z/(kn^2)=\varinjlim_{n\in\Z_{>0}}\Z/(kn^2)=\mathbb{Q}/\Z$. The colimit is indexed according to divisibility. Notice that, for any $n$, we have $\Z/k\subset \Z/(kn^2)$, and therefore $\Z/k=\varprojlim_{n} \Z/(kn^2)$ is the invertible subsymmetry.

\subsection{Non-Linear Scalar Electrodynamics}\label{subsection:electrodynamics}
In this final, and most involved example, we consider (3+1)d free $\rU(1)$-gauge theory (that is, Maxwell theory), which has a nontrivial parameter space associated to the values of the couplings in the theory. Through gauging the parameter space we will show how to realize an $\SL(2,\Z)$-duality symmetry in four-dimensional axion-dilaton Maxwell theory, as well as non-invertible symmetries, via Proposal \ref{proposal:gauge}.

We begin by explaining how Maxwell theory is realized, which provides data that will be important for the next step of gauging. Let $\cY= \rB \rU(1)$ and we will gauge $\cY$ on the trivial (3+1)d theory. We postulate that the target category is sufficiently rich to encode both the linearization of the gauge theory and its defect structure. By the discussion in \S\ref{subsection:EM} and Proposition~\ref{prop:End}, these are realized by the charges of Wilson and 't Hooft operators. In particular, the theory contains an integral lattice of electric and magnetic charges,  labeled by
\begin{equation}
    (q_e,q_m)\in \Z^2_{\mathrm{em}}.
\end{equation}

The classical action for this theory is given by
\begin{equation}
    S_\tau=\int _{\cM_4}\left(\frac{1}{2e^2}f\wedge \star f +\frac{i\theta}{8\pi^2}f\wedge f \right) \ ,
\end{equation}
depending on the marginal parameters $e^2\in \bR^+$ and $\theta \in \bR$, that can be conveniently packaged into a parameter
\begin{equation}
    \tau =\frac{\theta}{2\pi}+\frac{4\pi i}{e^2} \in \mathbb{H}\,.
\end{equation}
Thus the family of Maxwell theories gives a map
\begin{equation}
    \cZ_{\mathrm{Max}}:\mathbb H \longrightarrow \bbT,
\end{equation}
from the upper half plane to the space of four-dimensional theories. In this example we take the parameter space to be the upper half plane itself,
\begin{equation}
    \cX=\mathbb H,
\end{equation}
rather than the modular quotient. Gauging $\cX$ means that we promote the parameter $\tau$ to a spacetime dependent field
\begin{equation}
    \tau:\cM_4\longrightarrow \mathbb H
\end{equation}
and then integrate over such maps in the path integral. In other words, the gauged theory is Maxwell theory coupled to a non-linear $\sigma$-model whose target is the space of couplings.

To define the dynamical gauging we must specify a metric on $\mathbb H$. The natural choice is the \textit{Poincaré metric}
\begin{equation}
    ds^2_{\mathbb H}=\frac{d\tau d\overline{\tau}}{(\operatorname{Im}\tau)^2},
\end{equation}
which gives the action
\begin{equation}\label{eq:scalarelectrodynamics}
    S=\int_{\cM_4}\left(
    \frac{\operatorname{Im}\tau}{8\pi} f\wedge \star f
    +\frac{i\,\operatorname{Re}\tau}{4\pi} f\wedge f
    +\frac{R_\tau^2}{2}\frac{d\tau\wedge \star d\overline{\tau}}{(\operatorname{Im}\tau)^2}
    \right).
\end{equation}
This is the four-dimensional axion-dilaton Maxwell theory, in the presentation where the axion-dilaton takes values in the upstairs space $\mathbb H$.

Classically, the Poincaré metric is preserved by $\PSL(2,\bR)$ \cite{Gaillard:1997zr}, and indeed Maxwell's equations are covariant under the corresponding electric-magnetic duality transformations. In particular we see that if $\gamma=\left(\begin{smallmatrix}a&b\\ c&d\end{smallmatrix}\right)$, then the coupling transforms as
\begin{equation}
    \tau\longmapsto \gamma\tau=\frac{a\tau+b}{c\tau+d},
\end{equation}
while the field strength and its dual transform as a doublet
\begin{equation}
    \binom{f_D}{f}\longmapsto
    \gamma \binom{f_D}{f}.
\end{equation}
Here $f_D$ denotes the dual field strength obtained by differentiating the action with respect to $f$, with the normalization chosen so that $d f=0$ and $d f_D=0$ are respectively the Bianchi identity and the equation of motion. This is the usual subtlety of electric-magnetic duality: the symmetry is not manifest as an off-shell transformation of a single gauge potential, but it is a symmetry of the equations of motion; its lattice-preserving subgroup survives quantum mechanically, subject to the anomaly discussed below.

Quantum mechanically the continuous group does not survive. Under Proposal \ref{proposal:gauge} and Proposition \ref{prop:omni}, the  relevant automorphism group of the theory after gauging $\mathbb{H}$ is not the automorphism group of $\mathbb H$ as a bare space, but rather the group
\begin{equation}
    \Aut(\mathbb H,ds^2_{\mathbb H},\Z^2_{\mathrm{em}})\cong \SL(2,\Z),
\end{equation} 
i.e. automorphisms of the Maxwell family that preserve the Poincaré metric and the electric and magnetic charge lattice. If we forget charge conjugation, then one quotients this symmetry by $\{\pm I\}$. We will assume the spin and line-operator choices for which the full $\SL(2,\Z)$ duality group is present; on non-spin four-manifolds, or for different choices of global form, one should replace it by the appropriate congruence subgroup.

The following is the sense in which gauging the space $\mathbb H$ produces a $0$-form symmetry. The resulting symmetry is not the stabilizer of a single point of $\mathbb H$. Rather, it is the automorphism group of the entire family of Maxwell theories, together with the metric and the electromagnetic charge lattice. This is one of the main differences between this example and the Schwinger model of \S\ref{subsection:2dQED}. In the Schwinger model the $\rU(1)$ symmetry appears at the fixed point $\overline M=0$ of the residual $\rU(1)$ action on the physical parameter space. Here no point of $\mathbb H$ is fixed by the full $\SL(2,\Z)$. Instead the whole family \(\cZ_{\mathrm{Max}}\) is equivariant under $\SL(2,\Z)$, and this equivariance becomes an honest global symmetry after $\tau$ is made dynamical. 

The familiar fixed points are recovered after choosing a vacuum. Since the scalar potential for $\tau$ is absent in \eqref{eq:scalarelectrodynamics}, the theory has a moduli space of constant vacua. Expanding around a vacuum $\tau=\tau_0$, the full duality group is spontaneously broken to the stabilizer of $\tau_0$. For a generic point the stabilizer is generated only by $-I$ in $\SL(2,\Z)$, which acts by charge conjugation on the electromagnetic lattice. At some special points the stabilizer is enhanced:
\begin{equation}
    \tau=i \quad \Longrightarrow \quad \text{Stab}_{\SL(2,\Z)}(\tau)\cong \Z/4,
\end{equation}
generated by $S$, while
\begin{equation}
    \tau=e^{2\pi i/3} \quad \Longrightarrow \quad \text{Stab}_{\SL(2,\Z)}(\tau)\cong \Z/6,
\end{equation}
generated by $ST$. After quotienting by $\{\pm I\}$ these become the usual $\Z/2$ and $\Z/3$ orbifold stabilizers. Equivalently,
\begin{equation}
    \PSL(2,\Z)\cong \Z/2 * \Z/3
\end{equation}
is generated by the two  stabilizers. Thus the non-abelian center symmetry of the $\mathbb H$-gauged theory is not itself a point stabilizer; it is the group which organizes the stabilizers of the special vacua into a single automorphism group of the parameter space.

There is one more quantum subtlety. On a general four-manifold the Maxwell partition function is not strictly invariant under duality transformations, but transforms as a modular form with weights determined by the Euler characteristic and signature. This can be interpreted as a mixed anomaly between the duality symmetry and gravity. In the language of the present paper, this is extra data living in the target category $\bbT$, just as in the discussion of Chern-Simons theory in \S\ref{subsection:CS}. For the purpose of identifying the center symmetry produced by gauging $\mathbb H$, this means that the $\SL(2,\Z)$ symmetry may be anomalous or relative unless the corresponding gravitational counterterms have been specified.

\subsubsection{The Non-Invertible symmetries of Non-Linear Scalar Electrodynamics}\label{subsubsection:noninvelectrodynamics}

Aside from the invertible $\SL(2,\Z)$-symmetry, the theory includes non-invertible symmetries whose transformation labels enlarge to $\SL(2,\mathbb Q)$ \cite{Niro:2022ctq,Hasan:2024aow}. The topological defects of this categorical 0-form symmetry have been explicitly constructed in \cite{Apruzzi:2025byj}. Here we show that the existence of this symmetry can be understood similarly to the Axion-Maxwell example. In fact the action of these categorical symmetries on local operators is invertible, while their non-invertibility is manifested in the action on line defects, compatibly with the absence of a 2-form symmetry in the theory. Therefore we can recover this symmetry structure from our gauging procedure, but with an important difference.

Let $\cD$ denote the full algebra of physical and auxiliary defects of this theory, and let $\cW\subset\cD$ retain those with electromagnetic charges in a finite-index sublattice of $\Z^2_{\mathrm{em}}$, together with their compatible fusion and gluing data. Write the retained charge sublattice as $M\cdot \Z^2_{\mathrm{em}}$, with $M$ an integral nonsingular matrix. Applying Proposition~\ref{prop:withdefects} to the family with this restricted defect content, the relevant automorphisms preserve this sublattice rather than the full electromagnetic lattice. This is the group
\begin{equation}
 \cS_{\cW}
 =\{\gamma\in\SL(2,\bR)\mid\gamma(M \cdot \Z^2_{\mathrm{em}})=M \cdot \Z^2_{\mathrm{em}}\}.
\end{equation}
These transformations are ordinary symmetries of $T_{\cW}$ and may permute its defects. As a modification of the invertible symmetries, we obtain $\cS_{\cW}$ as
\begin{equation}
 \cS_{\cW}
 =M\,\SL(2,\Z)\,M^{-1}
 \subseteq\SL(2,\mathbb Q).
\end{equation}
The zero-charge restriction has infinite index and is not included.

We now take the union of these symmetry groups over the admissible $\cW\subset\cD$ and close under composition, as in \eqref{eq:restricted-symmetry-union}. We note that every rational upper triangular transformation
\[
 \begin{pmatrix}1&a/b\\0&1\end{pmatrix},
 \qquad a\in\Z,\quad b\in\Z_{>0},
\]
preserves the finite-index lattice $\Z\oplus b\Z$. Together with $S\in\SL(2,\Z)$, these transformations generate $\SL(2,\mathbb Q)$. Consequently,
\begin{equation}
 \left\langle
 \bigcup_{\cW}\cS_{\cW}
 \right\rangle
 =\SL(2,\mathbb Q).
\end{equation}
Under the modified gauging, the symmetries of the restricted theories supply generators of the categorical symmetry, and composition of their labels corresponds to fusion of the resulting operators. The explicit defect construction is given in \cite{Apruzzi:2025byj}.

Unlike the previous example, \eqref{eq:restricted-symmetry-inclusion} does not hold. For $n>1$, restricting $\Z^2_{\mathrm{em}}$ to $\Z\oplus n\Z$ loses $S$, which no longer preserves the retained lattice, while gaining $\left(\begin{smallmatrix}1&1/n\\0&1\end{smallmatrix}\right)$. Thus the groups $\cS_{\cW}$ do not form a directed system under defect restriction, and the result is not a colimit along these restrictions.

\section{Formalizing the Gauging Functor}\label{section:gaugingmap}
Recall that the gauging functor  defined over the parameter space $\cX$ is notated $\int_\cX$. This was to emphasize its analogy with the path integral, and for performing a sum over $\cX$ for functors $F\in \Fun(\cX,\bbT)$. The goal of this section is to show how this integral can be given a precise presentation in the context when limits are the same as colimits in the target category i.e. when the target is \textit{semiadditive}. Semiadditivity is an important property in the study of TQFTs, as it is used to make the 
\emph{finite path integral} rigorous. The higher versions of semiadditivity were introduced by Hopkins--Lurie \cite{HopkinsLurie,Harpaz}, and apply to situations when one gauges higher form symmetries. 

In this section we show that our gauging proposal has a precise mathematical instantiation given by the finite path integral. 
  Along the way, we will prove some stronger statements, namely that the (co)limit functor can also serve as a mathematically precise example of a gauging functor.  Such functors then give rise to notions of a path integral, even when the target category fails to be semiadditive.  In \S\ref{subsection:geometric} this will be used in the setting of geometrically-constructed TQFTs to make rigorous the gauging functor for parameter spaces that may not be finite.

\subsection{Limits and Colimits}
\,

\begin{definition}
Let $\nCat$ be the category of $(\infty,n)$-categories.  Let $*\in \nCat$ be the terminal object; functors out of $*$ classify objects.  Let $\cX, \cE\in \nCat$ and $\Fun(\cX,\cE)\in \nCat$ be the category of functors between them.  The unique functor $p:\cX\to *$ induces a restriction functor
\begin{equation}
    \mathrm{const}:\cE\simeq \Fun(*,\cE)\xrightarrow{-\circ p} \Fun(\cX, \cE). 
\end{equation}
\begin{itemize}
    \item  For any $e\in \cE$, the image $\mathrm{const}(e)\in \Fun(\cX, \cE)$ is called the \emph{constant functor} on $e$. 
    \item Let $F: \cX \to \cE$ be an $n$-functor.  A \emph{colimit} for $F$ (if it exists) is a corepresenting object $\colim_ \cX F$ for the following $n$-copresheaf on $\cE$
    \begin{equation}
    \Fun(\cX, \cE)(F,\mathrm{const}(-))\simeq \cE(\colim_\cX F,-)
    \end{equation}
    \item Similarly, a \emph{limit} for $F$ (if it exists) is a representing object $\lim_\cX F$ for the following $n$-presheaf on $\cE$
    \begin{equation}
        \Fun(\cX, \cE)(\mathrm{const}(-), F)\simeq \cE(-, \lim_\cX F). 
    \end{equation}
\item  Denote by $\Fun^{\colim}(\cX ,\cE)\subset \Fun( \cX,\cE)$ the full subcategory on those functors which admit colimits.  Denote by 
\begin{align}
    \colim:\Fun^{\colim}(\cX ,\cE)&\to \cE 
    \\ F &\mapsto \colim_{\cX}F
\end{align}
the functor which takes a diagram to its colimit.  Similarly denote by $\mathrm{lim}:\Fun^{\lim}(\cX ,\cE)\to \cE$ the functor which takes a diagram to its limit. 
\end{itemize}
\end{definition}

The assignment of a diagram to its colimit enjoys additional functoriality.  Not only is it functorial in natural transformations between functors, but also functorial with respect to changes of index category.  That is, a \emph{lax triangle} between diagrams induces a morphism of colimits.  A lax triangle between $F:\cX\to \cE$ and $F':\cX'\to \cE$ is a diagram of the form 
\begin{equation}
\begin{tikzcd}
\cX\ar[dr,swap,"F"{name=A}]\ar[rr,"\phi"]& &\cX'\ar[dl,"F'"{name=B}]\\
& \cE. \ar[from=A, to=B, shift left=3.7, Rightarrow,"\eta"]
\end{tikzcd}
\end{equation}

\begin{definition}
The \emph{lax overcategory} of $\cE$, denoted by $\mathrm{Lax}(\cE)$, is the unstraightening of the functor $\Fun(-,\cE):\Cat^\op \to \Cat$.  Informally, its objects are pairs of a category $\cX\in \Cat$ and a functor $F:\cX \to \cE$, and morphisms are lax triangles over $\cE$. 
\end{definition}

\begin{theorem}[Section 3.2 \cite{mazel2015all}]\label{thm:GlobalColim}
Let $\mathrm{Lax}^{\colim}(\cE)\subset \mathrm{Lax}(\cE)$ be the full subcategory on those functors which admit colimits.  The \emph{global colimit functor} $\colim:\mathrm{Lax}^{\colim}(\cE)\to \cE$ takes a diagram to its colimit.  There is analogously a \emph{global limit functor} out of (a subcategory of) the \emph{oplax overcategory} that takes a diagram to its limit. 
\end{theorem}

\begin{warning}
Theorem \ref{thm:GlobalColim} applies only for (co)limits of $(\infty,1)$-categories, and so the following result only holds for limits and colimits of $(\infty,1)$-categories.  We expect that a statement analogous to Theorem \ref{thm:GlobalColim} also applies for (co)limits of $(\infty,n)$-categories, in which case the same proof as below implies the analogous statement for (co)limits of $(\infty,n)$-categories. 
\end{warning}

\begin{theorem}\label{thm:ColimGaugingFunc}
The functor $\colim$ factors uniquely as 
\begin{equation}
    \begin{tikzcd}[row sep=0.2cm]
       \Fun^{\colim}(\cX ,\cE)\ar[rr,"\colim"]\ar[dr]&& \cE\\
        & \Fun^{\colim}(\cX ,\cE)/\!/ \Aut(\cX)\ar[ur]. 
    \end{tikzcd}
\end{equation}
The analogous statement is true for the limit functor. 
\end{theorem}
\begin{proof}
The functor $\Fun^{\colim}(\cX,\cE)\to \mathrm{Lax}^{\colim}(\cE)$ takes each $F:\cX\to \cE$ to the apparent object in $\mathrm{Lax}^{\colim}(\cE)$ and each natural transformation to a lax triangle with $\phi=\id$. 

$\Fun^{\colim}(\cX,\cE)/\!/ \Aut(\cX)$ is the subcategory of $\mathrm{Lax}^{\colim}(\cE)$ on those objects where the source category is $\cX$, and those morphisms which are lax triangles with $\phi\in \Aut(\cX)$.  Since $\id:\cX\to \cX$ is an automorphism, the functor $\Fun^{\colim}(\cX, \cE)\to \mathrm{Lax}^{\colim}(\cE)$ clearly factors through this subcategory.
\begin{equation}
    \begin{tikzcd}[row sep=0.5cm]
        \Fun^{\colim}(\cX ,\cE)\ar[d,dotted]\ar[rr,"\colim"]\ar[dr]&& \cE\\
       \Fun^{\colim}(\cX ,\cE)/\!/ \Aut(\cX)\ar[r]& \mathrm{Lax}^{\colim}(\cE)\ar[ur,swap,"\colim"]. 
    \end{tikzcd}
\end{equation}
This gives the desired result.  The case for limits is entirely similar, using the oplax overcategory instead of lax. 
\end{proof}

 By the cobordism hypothesis discussed in \S\ref{subsection:TQFTs}, we get the following result.
\begin{corollary}
    Let $\cX$ be a space and let $\bbT^{\leq 0}$ be the underlying space of a symmetric monoidal $n$-category with duals which admits $\cX$-indexed colimits.  The functor $\colim$ provides a gauging functor for $\cX$-parameterized families of framed $n$-dimensional TQFTs.
    \begin{equation}
\begin{tikzcd}[row sep=0.3cm]
   \Fun(\cX, \bbT^{\leq 0})\ar[rr,"\colim"]\ar[dr]& & \bbT^{\leq 0}\\
   & \Fun(\cX, \bbT^{\leq 0})/\!/ \Aut(\cX)\ar[ur]
\end{tikzcd}
    \end{equation}
    The analogous statement is true for the functor $\lim:\Fun(\cX,\bbT^{\leq 0})\to \bbT^{\leq 0}$ when $\bbT^{\leq 0}$ admits $\cX$-indexed limits. 
\end{corollary}

\subsection{Semiadditivity Précis}\label{subsection:semiadd}
We now turn our attention to finite path integrals.  For this, we will require the notion of semiadditivity for the target category, which will give rise to the gauging map.

\begin{definition}
    A space $\cX\in \Spaces$ is \textit{$m$-truncated} if $\pi_i(\cX,x) = 0$, for all $i>m$ and $x\in \cX$.  An \textit{$m$-type} is an $m$-truncated space. 
\end{definition}

\begin{definition}
A \textit{$\pi$-finite $m$-type} is an $m$-type such that $\pi_i(\cX,x)$ is finite for all $i\in \mathbb{Z}_{\geq 0}$ and $x\in \cX$.  A space is \textit{$\pi$-finite} if it is a $\pi$-finite $m$-type for some $m$.  
\end{definition}

\begin{example}\label{ex:classifyingspace}
Let $G$ be a finite group.  Then $\rB G$ is a $\pi$-finite 1-type.  If $G$ is finite and abelian, then $\rB^m G$ is a $\pi$-finite $m$-type.   
 \end{example}

\begin{example}\label{ex:-2}
    A space is a $(-2)$-type if it is contractible. The category of $(-2)$-types is given by $\{\pt\}$. A space is a $(-1)$-type if it is either empty or contractible. There is a unique map  $\emptyset\to \pt$, and hence the category of $(-1)$-types is $\{\emptyset\to \pt\}$. A space is a 0-type if it is a discrete set, and a space is a $\pi$-finite 0-type if it is a finite discrete set. Hence, we denote the category of $\pi$-finite 0-types by $\mathbf{FinSet}$.
\end{example}


We first recall the notions of $m$-semiadditivity for $m\in \{-2,-1, 0\}$.  $0$-semiadditivity is the usual notion of semiadditivity.  

\begin{definition}\hfill 
\begin{itemize}
    \item  Every category is $(-2)$-semiadditive.
As discussed in Example \ref{ex:-2}, the only $(-2)$-type is `$\pt$', and a functor $F:\pt\to \cC$ picks out an object of $\cC$. Limits or colimits of $F$ are equivalent because they are both given by the chosen object. 
    
    \item We now consider limits and colimits indexed by $\pi$-finite $(-1)$-types.  We consider the unique functor $\emptyset \to \cC$, whose limit is the terminal object $\top$ and whose colimit is the initial object $\bot$.  We say that $\cC$ is $(-1)$-semiadditive when the unique map $\bot\to \top$ is an equivalence.  This is to say, $\cC$ is $(-1)$-semiadditive when it has a \textit{zero object}.
    \item We now consider limits and colimits indexed by $\pi$-finite $0$-types.  Let $\cX$ be a finite set and $F:\cX\to \cC$.  Then $\colim_{\cX} F = \coprod_{x\in \cX}F(x)$ and $\lim_{\cX} F = \prod_{y\in \cX} F(y)$.  A map $\coprod_ {x\in \cX} F(x)\to \prod_{y\in \cX} F(y)$ is a matrix, where the $(x,y)$-entry is a map $F(x)\to F(y)$.  
    
    If $\cC$ is $(-1)$-semiadditive, then we can use the $0$ object to construct such a matrix.  We take the diagonal $(x,x)$ entries to be identities $F(x)\to F(x)$, and the off diagonal entries for $(x,y)$ with $x\neq y$ to be the $0$-map $F(x)\to 0\to F(y)$.  This is called a \emph{norm map}. 

   $\cC$ is \textit{$0$-semiadditive} if it admits (co)limits indexed by $\pi$-finite $0$-types, it is $(-1)$-semiadditive, and the norm map $\colim_{\cX}F\to \lim_{ \cX}F$ is an equivalence for all functors $F:\cX\to \cC$. 
\end{itemize}
\end{definition}
When limits and colimits indexed by $\pi$-finite $(m-1)$-types agree in a canonical way and $\cX$ is a $\pi$-finite $m$-type, Hopkins and Lurie define a norm map which compares limits and colimits indexed by $\cX$ \cite{HopkinsLurie}.  Semiadditivity is then defined inductively.  
    
\begin{definition}
   A category $\cC$ is $m$-semiadditive if it is $(m-1)$-semiadditive, and, for all $\pi$-finite $m$-types $\cX$ and functors $F:\cX \to \cC$, $F$ admits a (co)limit, and the canonical norm map $\colim_\cX F\to \lim_\cX F$ is an equivalence. 
\end{definition}

\begin{corollary} \label{thm:gaugingmap}
    Let $\cX$ be a $\pi$-finite $m$-type, and let $\bbT$ be an $m$-semiadditive $n$-category. The map $\int_\cX : \Fun(\cX,\bbT) \to \bbT$, which takes a functor to its (co)limit,  factors through  $\Fun(\cX,\bbT)/\!/\Aut(\cX)$.
\end{corollary}

\begin{proof}
This is an immediate corollary of Theorem \ref{thm:ColimGaugingFunc}. 
\end{proof}
    
A $1$-semiadditive category will be sufficient to define gauging of finite group $0$-form symmetry.  We will unravel the content of $1$-semiadditivity in an example. 
\begin{example}
Let $\cC=\Vect_{\mathbb{K}}$ be the category of vector spaces over a characteristic $p$-field $\mathbb{K}$.  $\Vect_\mathbb{K}$ has direct sums: it is $0$-semiadditive.  We want to consider (co)limits indexed by $\pi$-finite $1$-types.  We may restrict to the case $\cX= \rB G$, where $G$ is a finite group, since any $\pi$-finite 1-type is a finite disjoint union of spaces of this form.  A functor $V:\rB G\to \Vect_{\mathbb{K}}$ is a $G$-representation.  $\colim_{\rB G} V = V_G$ gives the $G$-coinvariants and $\lim_{\rB G} V= V^G$ gives the $G$-invariants.  There is a norm map $\mathrm{Nm}:V\to V$ that sends $v \mapsto \Sigma_{g\in G} \,g v$. We note that the sum lands in the subspace of $G$-invariants, and moreover, the map factors through $G$-coinvariants. We get a map $\mathrm{Nm}:V_G\to V^G$.  This map is an equivalence when $p$ does not divide the order of $G$.  Then $\Vect_{\mathbb{K}}$ is $1$-semiadditive when $\mathbb{K}$ has characteristic $0$.  
In fact, if $\mathbb{K}$ has characteristic $0$, then $\Vect_{\mathbb{K}}$ is $m$-semiadditive for all $m$ by \cite[Corollary 4.4.21]{HopkinsLurie}. 
\end{example}

We will now present a second characterization of semiadditivity, which will be used in the following proofs.  When this characterization is applied in the context of \emph{parameterized semiadditivity} and \emph{geometric categories}, this has the additional benefit of allowing us to speak of speak of ``sums'' over spaces which are not finite.

We have previously seen that colimits play an important role in the gauging functor for finite symmetries and constructing TQFTs. This still holds in the geometric setting, where one can take colimits indexed by a stack. Thus it is still possible to rigorously define a notion of a TQFT obtained by gauging a continuous group $G$. We refer to \cite{CLL,CLL2026,Carmeli2026,Stockall:geometric,Stockall:2026exp} for further technical details.

\begin{theorem}\label{thm:ParamSemiadd}
\cite{CLL,CLL2026,Stockall:2026exp}
Let $\cH\subset \cS$ be a subcategory of the category of (possibly geometric) spaces which is closed under finite limits, and contains the terminal space.  Then a geometric category $\cC$ admits colimits indexed by all $H\in \cH$ if and only if the functor 
\begin{equation}
    \mathcal{H}^{\op}\to \mathcal{S}^{\op}\xrightarrow{\Fun(-,\cC)} \Cat
\end{equation}
Lifts to a functor out off a certain 2-category $\mathrm{span}_{1+\frac{1}{2}}(\cH)$ of spans in $\cH$.  $\cC$ is $\cH$-semiadditive if and only if this functor lifts to functor out of a the 2-category of spans $\mathrm{span}_2( \cH)$.  
\end{theorem}

\subsubsection{Application to functorial topological field theories}\label{subsubection:functorialdiscrete}

The cobordism hypothesis, as discussed in \S\ref{subsection:TQFTs},
allows us to define TQFTs from fully dualizable objects of a target category. 
A particularly desirable situation is one in which the target category is constructed so that \textit{every} object is \textit{fully} dualizable. 

One way of constructing such a target category is to begin with a simple category where one already knows that all objects are dualizable, and then take the  ``condensation completion''.  The work of \cite{GaiottoJohnsonFreyd} demonstrates that there is a precise categorical substitute for the condensation completion given by the \emph{Cauchy completion}: the completion under absolute colimits.  This is further justified by \cite{Zetto,RZ}, where it is proven that the Cauchy completion of a rigid category is again rigid.   

Following \cite{stefanich2025categorification,Stockall:2026exp}, the target categories of Theorems \ref{thm:FiniteTarget} and \ref{thm:GeometricTarget} are constructed by beginning with a category of iterated spans, which is known to be rigid, replacing its top layers with some linearization, and then Cauchy completing.  Moreover, these higher target categories are equipped with a notion of ``categorified sheaf theory''.  We present a (somewhat informally worded) conjecture here, which will be treated in future work. 

\begin{conjecture}\label{conj:ShLim}
Let $\cC$ be a category with finite limits, and $\Sh:\cC^\op\to \Cat$ be a 3-functor formalism.  If $\Sh$ takes colimits to limits, then so do the categorified sheaf theories $\nSh:\cC^\op\to \nCat$. 
\end{conjecture}

The following is a result of applying this construction to spans of $\pi$-finite spaces. 


\begin{theorem}[{\cite{Stockall:2026exp}}]\label{thm:FiniteTarget}
    Let $\mathbb{K}$ be a characteristic-$0$ field.  There are $n$-categories $\nV_ \mathbb{K}$ such that 
    \begin{enumerate}
        \item $\nV_\mathbb{K}$ is fully rigid and $m$-semiadditive for all $m$. 
        \item $\Omega \npV_\mathbb{K} \simeq \nV_\mathbb{K}$. 
        \item $1 \mathcal{V}_\mathbb{K}\simeq \Vect^{\mathrm{fd}}_\mathbb{K}$. 
    \end{enumerate}
\end{theorem}

\begin{proof}

The category $\Vect^{\mathrm{fd}}_{\mathbb{K}}$ is $m$-semiadditive for all $m$, and so the functor $\Fun(-,\Vect^{\mathrm{fd}}_{\mathbb{K}}):\Htype_{\pi\text{-}\mathrm{fin}}^\op \to \Cat$, whose domain is the (opposite) category of $\pi$-finite spaces, lifts to a lax symmetric monoidal functor out of $\mathrm{span}_{2}(\Htype_{\pi\text{-}\mathrm{fin}})\to \Cat$ Theorem \ref{thm:ParamSemiadd}.  Moreover, for all $\cX\in \Htype_{\pi\text{-}\mathrm{fin}}$, the category $\Fun(\cX, \Vect_{\mathbb{K}})$ is rigid.  By \cite[Theorem 1]{Stockall:2026exp}, 
there is a sequence of $n$-rigid symmetric monoidal $(\infty,n)$-categories $\nV_{\mathbb{K}}$ which are obtained from $\mathrm{span}_{n+1}(\Htype_{\pi\text{-}\mathrm{fin}})$ by changing enrichment along $\Fun(-,\Vect_{\mathbb{K}})$ and then iteratively cocompleting under absolute colimits, and $\Omega \npV_\mathbb{K}\simeq \nV_\mathbb{K}$.  By construction, this is equipped with a functor $\nSh(-/*): \mathrm{span}_{n+1}(\Htype_{\pi \mathrm{fin}})\to \nV_{\mathbb{K}}$.  Let $\mathds{1}\in \nV_\mathbb{K}$ be the unit, and denote $\nSh:= \hom_{\nV_\mathbb{K}}(\mathds{1},\nSh(-/*))$.  

By Conjecture \ref{conj:ShLim}, there is a natural isomorphism $\npSh(-)\simeq \Fun(-,\npV_\mathbb{K})$, so the functor $\Fun(-,\npV_\mathbb{K})$ lifts to a functor out of $\mathrm{span}_{n+2}(\Htype_{\pi\text{-}\mathrm{fin}})$.  It follows from Theorem \ref{thm:ParamSemiadd} that $\npV_\mathbb{K}$ is $\Htype_{\pi\text{-}\mathrm{fin}}$-semiadditive. 
\end{proof}

\begin{rem}
We believe that $\nV_\mathbb{K}$ can be identified with a category of (finite) higher vector spaces, as constructed in \cite{JohnsonFreyd2022}.  One can also regard this category as the Morita category of multifusion $(n-2)$-categories.  This will be considered in future work. 
\end{rem}

\begin{example}
Let $\mathbb K = \bC$.  Then, notice that $\mathbb C \cong \Omega^{n+1} \npV_\mathbb{C}$.  We apply the iterated delooping $\rB^{n+1}$ to both sides. Then the counit of the looping/delooping adjunction gives rise to functor 
\begin{equation}
\xi: \rB^{n+1}\mathbb{C}\simeq \rB^{n+1} \Omega^{n+1}\npV_\mathbb{C}\to \npV_\mathbb{C}. 
\end{equation}
Consider a finite group $G$ and a class $\omega \in \rH^{n+1}(\rB G, \mathbb{C}^\times)\simeq \pi_0 (\Fun_{E_0}(\rB G, \rB^{n+1} \mathbb{C}^\times))$.  Composing with the above functor gives a functor
\begin{equation}
    F: \rB G\xrightarrow{\omega} \rB^{n+1} \mathbb{C}^\times \xrightarrow{\xi}  \npV_\mathbb{C}. 
\end{equation}
By the cobordism hypothesis, this classifies an invertible $(n+1)$-dimensional TQFT with $G$-symmetry, i.e. a $G$-SPT.  The (co)limit of $F$ 
$$ \colim_{\rB G} F \in \npV_\mathbb{C}$$
 should be thought of as the category $\nRep^\omega(G)$ of (categorified) representations of $G$, twisted by the cocycle $\omega$.  The $(n+1)$-dimensional TQFT whose value on a point is $\colim_{\rB G} F$ can be identified with $(n+1)$-dimensional $G$ Dijkgraaf-Witten theory, twisted by $\omega\in \H^{n+1}(\rB G, \mathbb{C}^\times)$. 
 

We will now give a rough demonstration of why we might make this identification on the level of partition functions.  For a finite group $G$ and $\omega\in \rH^{n+1}(\rB G, \mathbb{C}^\times)$, the partition function of the $\omega$-twisted Dijkgraaf-Witten theory on an $(n+1)$-dimensional manifold $M$ is given by a sum over $G$-bundles on $M$
\begin{equation}\label{eq:DW}
    \cZ(M) = \frac{1}{|G|}\sum_{f:M\to \rB G} f^* \omega [M]\,.
\end{equation}
The value on $M$ of the theory classified by $\colim_{\rB G} \omega$ is give by a `sum over $G$-coinvariants'.  Using 1-semiaddivity, there is a map to $G$-invariants is given by the norm map $\mathrm{Nm}$, and this norm map is invertible because we can divide by order of $G$.  Then semiaddivity ensures that the partition function on $M$ is given by `passing to $G$-gauge invariants'. 


In summary, if one begins with the $G$-SPT associated to $\omega$, then the theory that results after gauging the $G$-symmetry is the $\omega$-twisted Dijkgraaf-Witten theory.  This was well known physically: we have just recovered this rigorously using purely categorical means.  
\end{example}

\subsection{Geometric Target Categories}\label{subsection:geometric}
The previous section showed that the gauging of finite group symmetry can be computed using (co)limits.  However, many symmetry groups of physical interest, including those appearing in the examples of \S\ref{section:examples}, are continuous.  

To treat gauging over continuous parameter spaces, it is necessary to enhance our categories so that their collections of objects and morphisms are sensitive to the geometry of the parameter space, and not only to its  homotopy type. Categories with this additional structure are called \emph{geometric categories}, and used to develop a theory of categorical gauging for algebraic group symmetry in \cite{Stockall:geometric}.  One may similarly consider smooth structures in the category of symmetry operators \cite{Gripaios:2023ups}, allowing for categorical treatment of Lie group symmetry.  This is currently being studied by \cite{SSvD}. In this section we explain how TQFTs can be realized from gauging continuous $G$-symmetry in the setting of geometric categories.

\begin{example}
Let $\cX$ be an algebraic stack over a characteristic $0$-field $\mathbb{K}$.  A canonical example of (algebro-) geometric $n$-category is given by $\nQcoh(\cX)$, the category of (higher) quasicoherent sheaves on $\cX$.  One should think of this as the category of ``families of $n$-vector spaces'' parameterized by $\cX$.  If $G$ is an affine algebraic group, then an object in $\nQcoh(\rB G)$ is a presentable $(n-1)$-category with a $G$-action.  These are the types of objects used to treat categorical symmetries in \cite{Stockall:geometric}. 
\end{example}

\begin{definition}[Definition 1.1.8 \cite{DrinfeldGaitsgory}]
   Let $\mathbb{K}$ be a characteristic-$0$ field.  An algebraic stack $\cX$ over $\Spec{\mathbb{K}}$ is called \emph{QCA} if it is quasicompact, the automorphism groups of its geometric points are affine, and the classical inertia stack ${}^{cl}(\cX\times_{ \cX \times \cX} \cX)$ is of finite presentation over ${}^{cl}\cX$. 
   Let $\Stk$ denote the category of QCA stacks over $\mathbb{K}$. 
\end{definition}

\begin{example}
Let $G$ be a reductive affine algebraic group over $\mathbb{K}$.  Then the classifying stack $\rB G$ is QCA. 
\end{example}

\begin{lemma}
The functor $\Qcoh:\Stk^\op\to \Pr$ is limit preserving and defines a presentable 6-functor formalism.  That is, it lifts to a lax symmetric monoidal functor $\Qcoh:\mathrm{span}_{1+\tfrac{1}{2}}(\Stk)\to \Pr$.\footnote{The category $\mathrm{span}_{1+\tfrac{1}{2}}(\Stk)$ is the bicategory where the objects are stacks, 1-morphisms are spans of stacks, and 2-morphisms are maps of spans, rather than spans between spans. In general, $\mathrm{span}_{n+1}$ is an $(n+1)$-category whose objects are spans and higher morphisms are spans of spans etc. but at the last level the morphism is given by a map of spans.}
\end{lemma}

\begin{proof}
    The functor $\Qcoh:\Stk^\op\to \Pr$ preserves limits by \cite[Proposition 1.1.12]{LurieDAGV}.  For any morphism $f:\cX\to \cY$ in $\Stk$, the morphism $f^*:\Qcoh(\cY)\to \Qcoh(\cX)$ has a right adjoint $f_*$ by the adjoint functor theorem. 
    
    To show that $\Qcoh$ lifts to a lax symmetric monoidal functor out of $\mathrm{span}_{1+\tfrac{1}{2}}(\Stk)$, it suffices by the universal property of $\mathrm{span}_{1+\tfrac{1}{2}}(\Stk)$ \cite[Theorem 3.2.2]{GaitsgoryRozenblyum} to show that, for any map of QCA stacks $f$, the right adjoint $f_*$ preserves colimits (so that it is a morphism in $\Pr$) and satisfies a base change property.  Since any morphism out of a QCA stack is QCA \cite[Definition 1.1.9]{DrinfeldGaitsgory}, this follows from \cite[Corollary 1.4.5]{DrinfeldGaitsgory}. 
    
\end{proof}

\begin{theorem}\label{thm:AlgebraicTarget}\label{thm:GeometricTarget}
Let $\mathbb{K}$ be a characteristic-0 field.  When $n\geq 2$, there is a geometric $n$-category $\nbTheta_\mathbb{K}$ which is $(n-1)$-rigid and admits colimits indexed by all $\cX\in \Stk$. 
\end{theorem}

\begin{proof}
We begin by considering the functor $\Qcoh(-):\mathrm{span}_{1+\tfrac{1}{2}}(\Stk)\to \Pr$.  By \cite[Theorem 1]{Stockall:2026exp}, there is a sequence of $(n-1)$-rigid symmetric monoidal geometric $n$-categories $\nbTheta_{\mathbb{K}}$ which are obtained from $\mathrm{span}_{n+\frac{1}{2}}(\Stk)$ by changing enrichment along $\Qcoh$ and then iteratively completing under absolute colimits.  By construction, this is equipped with a functor $\nSh(-/\Spec(\mathbb{K})): \mathrm{span}_{n+\frac{1}{2}}(\Stk)\to \nbTheta_\mathbb{K}$.  Let $\mathds{1}\in \nbTheta_\mathbb{K}$ be the unit, and denote $\nSh:=\hom_{\nbTheta_\mathbb{K}}(\mathds{1}, \nSh(-/\Spec(\mathbb{K})))$.

For $\cX\in \Stk$, consider the unique morphism $f:\cX \to \Spec(\mathbb{K})$.  It follows from \cite[Proposition 11.1.9]{StefanichPhD} that $f^*:=\mathbf{nSh}(f)$ has a left adjoint $f_!$.  Finally, by Conjecture \ref{conj:ShLim}, $\mathbf{(n+1)Sh}(\cX)$ can be identified with the (geometric) cotensor $\Fun(\cX, \npbTheta_{\mathbb{K}})$ and the following diagram commutes
\begin{equation}
    \begin{tikzcd}
\npSh (\cX)\ar[r, shift left=2, "f_!"{name=A}]\ar[d,"\sim"{anchor=north, rotate=90}]& \npSh(\Spec(\mathbb{K}))\ar[d,"\sim"{anchor=north, rotate=90}]\ar[l,shift left=2, "f_*"{name=B}]\ar[from=A,to=B, phantom,"\dashv"rotate=-90]\\
\Fun(\cX, \npbTheta_\mathbb{K})& \ar[l,"\mathrm{const}"]\Fun(\Spec(\mathbb{K}),\npbTheta_\mathbb{K}). 
    \end{tikzcd}
\end{equation}
In particular, the functor $\Fun(-,\npbTheta_\mathbb{K})$ lifts to a functor out of $\mathrm{span}_{n+\frac{1}{2}}(\Stk)$.  It follows from Theorem \ref{thm:ParamSemiadd} that $\npbTheta_\mathbb{K}$ admits colimits indexed by $\cX\in \Stk$, when considered as a geometric 1-category over $\Spec(\mathbb{K})$. 
\end{proof}

\begin{warning}
    We would like to emphasize that we have only demonstrated that $\npV_\mathbb{K}$ is semiadditive as a 1-category, and similarly, that  $\npbTheta_\mathbb{K}$ admits colimits indexed by $\cX\in \Stk$ as a geometric 1-category.  We suspect that this proof also applies for $n$-categorical colimits, and that the correct definition of semiadditivity for $n$-categories is that the cotensoring functor lifts to a functor out of a higher span category.  If this is indeed the case, then we would conclude the results of Theorem \ref{thm:FiniteTarget} and Theorem \ref{thm:AlgebraicTarget} also for n-categorical colimits and semiadditivity. 
    
\end{warning}

\begin{construction}  
Let $\mathbb K = \mathbb C$.
The counit of the looping/delooping adjunction gives a pointed functor 
\begin{equation}
\rB^{n+1}\mathbb{C}\simeq \rB^{n+1} \Omega^{n+1} \npbTheta_\mathbb{C} \to \npbTheta_\mathbb{C}. 
\end{equation}

By construction, every object $\cC \in \npbTheta_\mathbb{C}$ is $(n-1)$-dualizable, and so $\cC$ classifies a once-categorified $(n+1)$-dimensional TQFT by the cobordism hypothesis.  Similarly, every 1-morphism $\cC\to \cD$ in $\npbTheta_ \mathbb{C}$ is once less than fully dualizable, and so classifies a once-categorified codimension-1 interface between the theories associated to $\cC$ and $\cD$. 

Let $G$ be a group stack.  According to the preceding argument, an object in $\Fun(\rB G, \npbTheta_\mathbb{C})$ classifies a once-categorified $(n+1)$-dimensional TQFT, together with defects in that theory labeled by $G$.  That is, an object of $\Fun(\rB G, \npbTheta_\mathbb{C})$ classifies a theory equipped with a $G$-symmetry.  In particular, for each $\omega \in \pi_0(\hom_{\Stk}(\rB G, \rB^{n+1 }\mathbb{C}^\times))$\footnote{As homs are taken between stacks, the class $\omega$ can be thought of as a class for a suitably geometric notion of cohomology for stacks, with coefficients in an algebraic group.}, the composition 
\begin{equation}
    \rB G \xrightarrow{\omega} \rB^{n+1}\mathbb{C}^\times \to \npbTheta_\mathbb{C}
\end{equation}
classifies an $(n+1)$-dimensional $G$-SPT.  If $G$ is a reductive affine algebraic group over $\mathbb{C}$, then $\rB G\in \Stk$.  Then $\colim_{\rB G}: \Fun(\rB G,\npbTheta_\mathbb{C})\to \npbTheta_\mathbb{C}$ provides a gauging functor when $(n+1)\geq 2$ by Theorems \ref{thm:ColimGaugingFunc} and \ref{thm:AlgebraicTarget}.  It takes an $(n+1)$-dimensional TQFT with $G$-symmetry to a new $(n+1)$-dimensional TQFT.  The object $\colim_{\rB G} \omega\in \npbTheta_{\mathbb{C}}$ classifies the theory obtained by gauging the SPT classified by $\omega$.  Informally, one should think of $\colim_{\rB G} \omega$ as a category $\nRep^\omega(G)$ of $\omega$-projective (categorified) $G$-representations.  

\end{construction}

\section*{Acknowledgments}
It is a pleasure to thank Abhinav Prem, and Jackson Van  Dyke
for helpful discussions. AA is supported by the UKRI Frontier Research Grant, underwriting the ERC Advanced Grant ``Generalized Symmetries in Quantum
Field Theory and Quantum Gravity''.
 DS would like to thank the University of Oxford for hosting him during part of the duration of the project. 
DS is supported by VILLUM FONDEN, VILLUM Young Investigator grant 421250. 
MY is supported by the EPSRC Open Fellowship EP/X01276X/1 and the Fund for Natural Science and the Adler Family Fund.

\section*{Statement on AI usage}

The main results and examples were largely completed before the arrival of the most advanced LLM tools. AI was used in checking a few details in the examples, and for proofreading.

\appendix

\section{Theories Not Captured by the Gauging Proposal}\label{appendix:Chernsimons}

Due to the subtleties of Chern-Simons theory discussed in \S\ref{subsection:CS}, and in particular its anomalous nature, it cannot be treated in exactly the same manner as the gauge theories arising from Proposal~\ref{proposal:gauge}. Strictly speaking the theories constructed by Proposal~\ref{proposal:gauge} correspond to the analogs of non-anomalous fully extended TQFTs, in the sense of \cite{Freed:2012bs}. On the other hand, Chern-Simons theory as a bosonic theory, is an \textit{anomalous} fully extended TQFT. In other words, to be able to realize topological order we would also need to prescribe a bulk for the theory; we explain the reason for this below.

Both the framing anomaly, captured by the  central charge, and the $\Z/k$-anomaly, can be seen from the full group which classifies anomalies for (2+1)d oriented theories with 1-form $\Z/k$-symmetry. Since the quantization procedure depends on a choice of linearization, the target category $\bbT$ must supply this information. In order to explain how to recover the anomaly we go back to the classification for anomalies given in \cite{Stockall:CEP}. We say that a category of theories $\bbT$ has non-anomalous $\cX$-symmetry if there is a trivial fibration $\pi_\cX :\cX \times \bbT \to \cX$. One can instead consider a fibration $\widetilde{\bbT}\to \cX$ whose fiber at any $x \in \cX$ is $\bbT$.

\begin{definition}\label{def:anomaly}
    A symmetry $\cX$ is anomalous on the category of theories $\bbT$ if there is a nontrivial fibration $\widetilde{\bbT}\to \cX$ with fiber $\bbT$ at every point $x \in \cX$.  Anomalies for $\cX$ are classified by sections of $\widetilde{\bbT}\to\cX$.
\end{definition}
From this definition we have:

\begin{theorem}\label{thm:anomalies}
    The category of anomalies for $n$-dimensional $\bbT$-valued theories with $\cX$ symmetry is equivalent to the category of functors 
    \begin{equation}
    \Fun(\cX, \rB\!\Aut(\bbT))\,.
\end{equation}
\end{theorem}

A key consequence of Theorem \ref{thm:anomalies} is that anomalies naturally live one categorical level higher than the theories themselves. For \((2+1)\)-dimensional theories associated to \(\rB^2\Z/k\), anomalies are therefore classified by the group
\begin{equation}
\pi_0 \left(\Fun(\rB^2\Z/k,\rB\!\,\Pic(\bbT))\right),
\end{equation}

which is equivalently the group classifying invertible (3+1)d TQFTs with \(\Z/k\) \(1\)-form symmetry by Remark \ref{rem:HInvertible}. Passing to the universal target identifies this group with the \textit{Anderson dual} of the bordism group
$\Omega^{\SO}_4(\rB^2\Z/k)$. Importantly, this bordism group contains a \(\Z\)-summand that is independent of the \(\Z/k\) symmetry. This contribution arises from the beyond-cohomology sector and is precisely the additional information detected by the universal target. Consequently, when the \(\Z/k\) \(1\)-form symmetry is switched off, the anomalies described in Equations~\eqref{eq:anomalyCS} and~\eqref{eq:anomalyBF} become trivial. However, the framing anomaly persists in the Chern-Simons theory due to the nontrivial \(\Z\)-summand. Thus, as an oriented theory, Chern--Simons theory remains naturally attached to a (3+1)d bulk, whereas BF theory defines an absolute (2+1)d TQFT.

We would like to elaborate further and provide some intuition for how one should think about the realization of Chern-Simons theory, if it does not arise from what we have called gauging.  Chern-Simons falls into a class of theories called topological order, which exhibit the same anomalous features.
Unlike how all fusion categories can determine a TQFT because they are the fully dualizable objects in a higher Morita category, not all fusion categories determine topological order. Actually, only those braided fusion $(n-2)$-categories with \textit{trivial center} give topological order in $n$-dimensions. 
This is what leads to the classification of topological orders in (2+1)d being given by nondegenerate braided fusion categories. 
One can show that having a trivial center is equivalent to Morita invertibility when the category is regarded as an object in a higher Morita category of fusion categories \cite{brochier2021invertible}. From this perspective, an important part of the study of topological order is its Morita class, which is encoded by an invertible bulk theory. However, all boundary theories of such an invertible bulk lie in the same Morita class, and thus it can also be difficult to determine how to realize a particular theory within that class without supplying finer information that is not just homotopical in the sense of Proposal \ref{proposal:gauge}. Furthermore, the data of the Morita class is not fed into the gauging proposal, and our gauging proposal does not realize theories up to invertible bimodules in any meaningful way.

We end this appendix by returning to our guiding principle: gauging should be understood as an appropriate colimit construction. Such a construction fails for Chern-Simons theory, because the relevant colimit does not exist. The underlying reason is that this theory is not fully extended when the target category is the one of fusion categories.
Attempts to fully extend the theory have not yet succeeded in a way that stays within the category of fusion categories. However, it has been proposed that it is possible to extend Chern-Simons to a point if it is not viewed as an object of the 3-category of tensor categories, but of a
3-category of bicommutant categories \cite{henriques2017chern}. A bicommutant category arises in operator-algebraic contexts, especially in the study of conformal nets and their representations. Unlike tensor categories, it is not defined by the usual finiteness conditions, but rather by a double-commutant property \cite{henriques2017bicommutant}. If one is willing to go beyond fusion categories e.g. to work with bicommutant categories, then we believe that it is possible to define Chern-Simons theory from our gauging proposal.


\bibliographystyle{alpha}
\bibliography{references.bib}

\end{document}